\documentclass[11pt,a4paper]{article}
\usepackage[a4paper,top=2.75cm,bottom=2.5cm,left=2.5cm,right=2.5cm]{geometry}

\usepackage[T1]{fontenc}
\usepackage[utf8]{inputenc}
\usepackage{times}
\usepackage{helvet}        % Helvetica for sans (headings)
\usepackage{graphicx}
\usepackage{xcolor}
\usepackage{titlesec}
\usepackage[most]{tcolorbox}
\usepackage{booktabs}
\usepackage{amsmath,amssymb}
\usepackage[numbers,sort&compress]{natbib}
\PassOptionsToPackage{hyphens}{url}
\usepackage[colorlinks=true]{hyperref}
\usepackage{enumitem}
\setlist{itemsep=4pt, parsep=0pt, topsep=4pt}

\definecolor{brandIndigo}{HTML}{4F46E5}
\definecolor{brandPurple}{HTML}{7C3AED}
\definecolor{brandPink}{HTML}{DB2777}
\definecolor{boxBg}{HTML}{F4F2FD}
\definecolor{boxLine}{HTML}{D9D2F5}

\hypersetup{linkcolor=brandPurple, citecolor=brandPurple, urlcolor=brandPurple}

\newcommand{\projecttitle}{PanPipe: Generalized Sequence Pipeline Parallelism across Attention Mechanisms for Long-Context LLM Training}
\newcommand{\projecturl}{https://github.com/baidu-baige/LoongForge}
\newcommand{\projectlogofile}{figures/loongforge-banner.png}  % replace with your own logo
\usepackage{amsmath}
\usepackage{bm}
\usepackage{algorithmic}
\usepackage{algorithm}
\usepackage{array,tabularx,booktabs,multirow}
\usepackage[table,xcdraw]{xcolor}
\usepackage{wrapfig}
\usepackage{makecell}
\newif\iftechreportthm
\techreportthmtrue
\usepackage{amssymb}

\newcounter{appthm}
\renewcommand{\theappthm}{\thesection.\arabic{appthm}}

\iftechreportthm
  \usepackage{xcolor}
  \usepackage{tcolorbox}
  \tcbuselibrary{breakable,skins}

  \providecolor{brandIndigo}{HTML}{4F46E5}
  \providecolor{brandPurple}{HTML}{7C3AED}
  \providecolor{boxBg}{HTML}{F4F2FD}
  \providecolor{boxLine}{HTML}{D9D2F5}
  \colorlet{proofTitle}{brandIndigo!60!black}

  \tcbset{
    techreportbase/.style={
      enhanced, breakable,
      colback=boxBg,
      colframe=boxLine,
      boxrule=0.45pt,
      arc=2pt, outer arc=2pt,
      left=9pt, right=8pt, top=6pt, bottom=6pt,
      before skip=8pt, after skip=6pt,
    },
    techreportthm/.style={
      techreportbase,
      borderline west={2.4pt}{0pt}{brandIndigo},
    },
    techreportsub/.style={
      techreportbase,
      borderline west={2.4pt}{0pt}{brandPurple},
    },
    techreportproof/.style={
      enhanced, breakable,
      colback=white,
      colframe=boxLine,
      boxrule=0pt,
      leftrule=1.1pt,
      sharp corners,
      left=8pt, right=2pt, top=2pt, bottom=2pt,
      before skip=4pt, after skip=8pt,
    }
  }

  \newenvironment{theorem}[1][]{%
    \begin{tcolorbox}[techreportthm]\refstepcounter{appthm}%
    \noindent\textbf{\color{brandIndigo}Theorem~\theappthm%
    \if\relax\detokenize{#1}\relax\else\ (#1)\fi.}\ \ignorespaces
  }{\end{tcolorbox}}

  \newenvironment{lemma}[1][]{%
    \begin{tcolorbox}[techreportsub]\refstepcounter{appthm}%
    \noindent\textbf{\color{brandPurple}Lemma~\theappthm%
    \if\relax\detokenize{#1}\relax\else\ (#1)\fi.}\ \ignorespaces
  }{\end{tcolorbox}}

  \newenvironment{proposition}[1][]{%
    \begin{tcolorbox}[techreportsub]\refstepcounter{appthm}%
    \noindent\textbf{\color{brandPurple}Proposition~\theappthm%
    \if\relax\detokenize{#1}\relax\else\ (#1)\fi.}\ \ignorespaces
  }{\end{tcolorbox}}

  \newenvironment{proof}[1][Proof]{%
    \begin{tcolorbox}[techreportproof]%
    \noindent\textbf{\textit{\color{proofTitle}#1.}}\ \ignorespaces
  }{\hfill\textcolor{brandIndigo}{\ensuremath{\square}}\end{tcolorbox}}

\else
  \newenvironment{theorem}[1][]{%
    \par\medskip\refstepcounter{appthm}%
    \noindent\textbf{Theorem~\theappthm%
    \if\relax\detokenize{#1}\relax\else\ (#1)\fi.}\ \itshape\ignorespaces
  }{\par\medskip}

  \newenvironment{lemma}[1][]{%
    \par\medskip\refstepcounter{appthm}%
    \noindent\textbf{Lemma~\theappthm%
    \if\relax\detokenize{#1}\relax\else\ (#1)\fi.}\ \itshape\ignorespaces
  }{\par\medskip}

  \newenvironment{proposition}[1][]{%
    \par\medskip\refstepcounter{appthm}%
    \noindent\textbf{Proposition~\theappthm%
    \if\relax\detokenize{#1}\relax\else\ (#1)\fi.}\ \itshape\ignorespaces
  }{\par\medskip}

  \newenvironment{proof}[1][Proof]{%
    \par\noindent\textit{#1.}\ \ignorespaces
  }{\hfill$\square$\par\medskip}
\fi
\def\eg{\emph{e.g.}}

\def\ie{\emph{i.e.}}

\usepackage{xspace}
\newcommand{\method}{PanPipe\xspace}
\newcommand{\tabincell}[2]{\begin{tabular}{@{}#1@{}}#2\end{tabular}}

\titleformat{\section}{\normalfont\sffamily\large\bfseries}{\thesection}{0.6em}{}
\titleformat{\subsection}{\normalfont\sffamily\normalsize\bfseries}{\thesubsection}{0.6em}{}
\titleformat{\subsubsection}{\normalfont\sffamily\normalsize\bfseries}{\thesubsubsection}{0.6em}{}

\begin{document}
\pagestyle{plain}

% =====================================================================
% Title header: banner logo (top-left) + rule, then title.
% =====================================================================
\thispagestyle{empty}
\vspace*{-1.4cm}
\noindent
\begin{minipage}[c][1.0cm][c]{\textwidth}
  % Position the icon and wordmark separately within the 1888 x 326 banner.
  \includegraphics[trim=0 0 1562bp 0,clip,height=1cm]{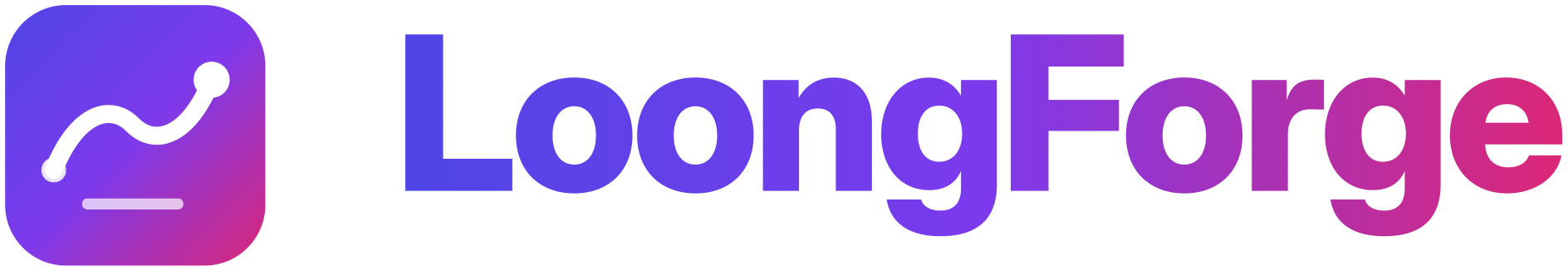}%
  \raisebox{-0.35mm}[1cm][0pt]{%
    \includegraphics[trim=368bp 0 0 0,clip,height=1cm]{\projectlogofile}}%
\end{minipage}\par
\par\vspace{1mm}
\noindent\textcolor{brandPurple!35!boxLine}{\rule{\textwidth}{1.25pt}}
\vspace{-6mm}
\begin{center}
  {\sffamily\bfseries\fontsize{16}{22}\selectfont \projecttitle\par}
\end{center}
\vspace{-2mm}
\noindent\textcolor{brandPurple!35!boxLine}{\rule{\textwidth}{1.25pt}}
\vspace{-7mm}

% ---- Author block (edit names/affiliations as needed) ---------------
\begin{center}
  {\sffamily\fontsize{12}{16}\selectfont \textbf{Lingyun Zhang}$^{1,*}$, \textbf{Shixi Yang}$^{1,*}$, \textbf{Kaige Mao}$^{2,1,*}$, \textbf{Henghua Zhang}$^{1,\dagger}$, \textbf{Shilei Gu}$^{1}$, \\ \textbf{Shiyong Li}$^{1}$, \textbf{Wenjie Huang}$^{3}$, \textbf{Xiaopeng Hong}$^{2,\ddagger}$, \textbf{Yanpeng Wang}$^{1, \ddagger}$\par}
\end{center}

% Keep the author notes flush left without changing body footnotes.
\makeatletter
\begingroup
  \renewcommand{\@makefntext}[1]{\noindent\@makefnmark#1}
  \footnotetext[1]{Baidu, Inc. \textsuperscript{2}Harbin Institute of Technology
    \textsuperscript{3}China Mobile Group Hubei Co., Ltd. Wuhan Branch}
  \renewcommand{\thefootnote}{\fnsymbol{footnote}}
  \footnotetext[1]{Equal contribution. \textsuperscript{\textdagger}Project leader.
    \textsuperscript{\textdaggerdbl}Corresponding authors.}
\endgroup
\makeatother

% ---- Shaded abstract box with project-link block --------------------
% \begin{tcolorbox}[colback=boxBg, colframe=brandPurple!35!boxLine, boxrule=0.6pt,
%   arc=3pt, left=12pt, right=12pt, top=10pt, bottom=10pt]
\begin{tcolorbox}[colback=boxBg, colframe=brandPurple!35!boxLine, boxrule=1.1pt,
  arc=3pt, left=20pt, right=20pt, top=10pt, bottom=10pt,
  before skip=0pt, after skip=0pt]
  \vspace{-2mm}{\centering\sffamily\bfseries\color{brandPurple}\fontsize{11}{13}\selectfont Abstract\par}\vspace{2mm}
  \small
  Sequence pipeline parallelism (SPP) improves the efficiency of long-context LLM training by scheduling sequence chunks as pipeline micro-batches. Most existing SPP methods target dense attention models, modeling chunk cost with a single function and balancing it across chunks. However, as modern LLMs adopt sparse, linear, and hybrid attention mechanisms, cost heterogeneity across attention operators, passes, and pipeline stages breaks the single-function assumption and can shift forward and backward cost peaks to different chunks, inflating the one-forward-one-backward (1F1B) slot-duration bound even under cost-balanced partitions. We present \textbf{\method}, a generalized SPP framework across attention mechanisms that addresses all three dimensions of heterogeneity. At its core, \method directly minimizes the 1F1B slot-duration bound via budget-decoupled bi-level solving over a unified yet heterogeneity-aware cost model with throughput-calibrated, pass- and stage-dependent coefficients, and executes the resulting partitions with an attention-mechanism-agnostic chunk scheduler. Compared with Megatron across three LLM architectures up to 1M tokens, \method achieves up to $1.45\times$ speedup and up to $2.15\times$ peak memory reduction, while enabling training in 18 configurations where Megatron runs out of memory. Compared with uniform splitting, \method delivers up to $1.30\times$ speedup, leading across all 24 runnable 256K--1M settings.

  \vspace{6pt}
  \noindent\textbf{GitHub:}~\url{\projecturl}
\end{tcolorbox}

% =====================================================================
% Body (skeleton — replace the "Content to be written." placeholders)
% =====================================================================
\section{Introduction}
\label{sec:intro}
\begin{wrapfigure}{r}{0.40\textwidth}
  \centering
  \vspace{-5.5mm}\includegraphics[width=0.83\linewidth]{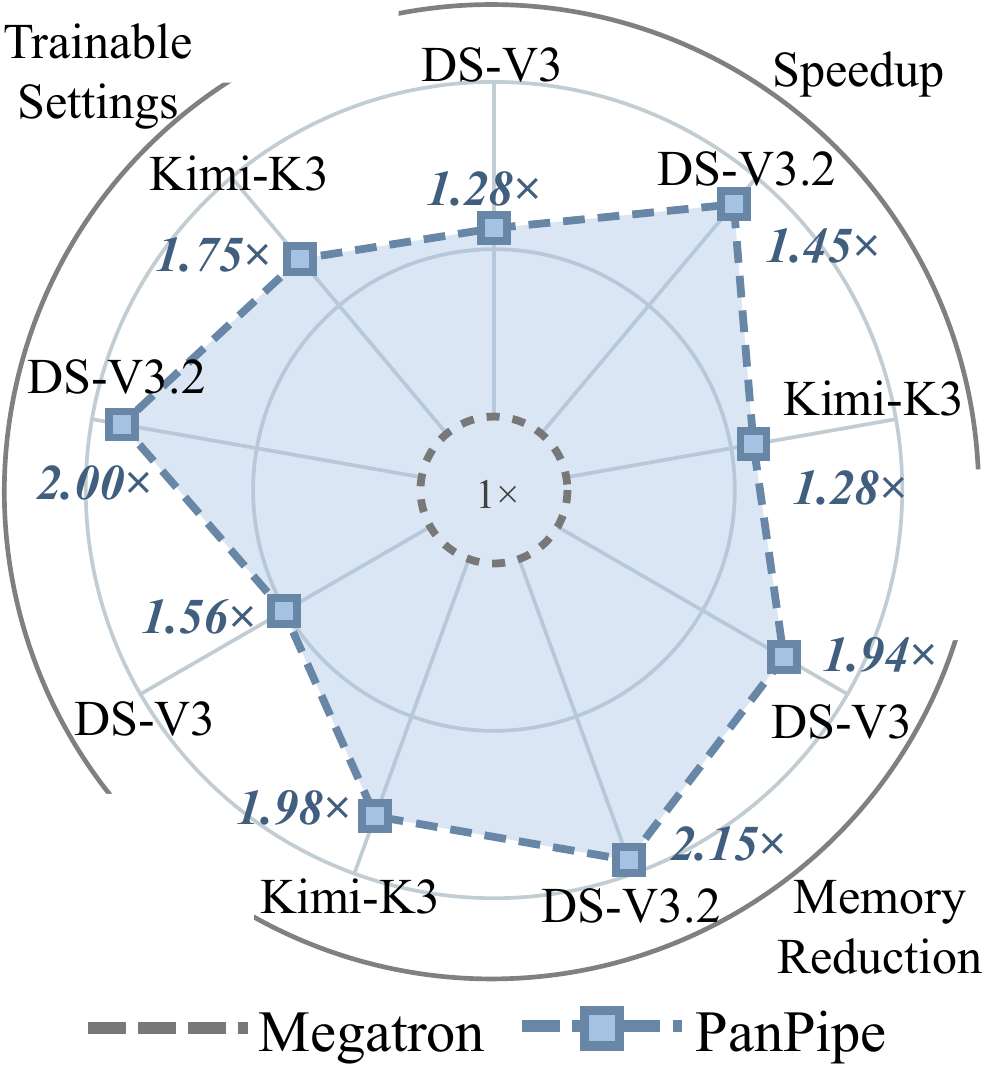}\vspace{-4mm}
  \caption{\textbf{Overall gains of \method over NVIDIA Megatron}~\cite{Megatron-LM} across LLMs with diverse attention mechanisms, with up to 1.45$\times$ speedup, up to 2.15$\times$ peak memory reduction, and 1.75$\times$ as many trainable configurations overall.}\vspace{-4mm}
  \label{fig:lidar}
\end{wrapfigure}

The rise of reasoning models~\cite{DeepSeek-r1, ChatGPT-o1}, together with the emergence of complex long-horizon agentic tasks~\cite{LHA_1, LHA_2}, has made long-context support an increasingly critical capability of large language models (LLMs). For example, the recently released GLM-5.2~\cite{GLM-5p2}, MiniMax M3~\cite{MiniMax-M3}, and LongCat-2.0~\cite{LongCat-2p0} all support context lengths of up to one million tokens. Acquiring this capability requires training on comparably long sequences, where the quadratic computation of standard attention and a memory footprint that scales with sequence length severely limit training efficiency.

\begin{figure}[t]
  \centering
  \includegraphics[width=0.99\linewidth]{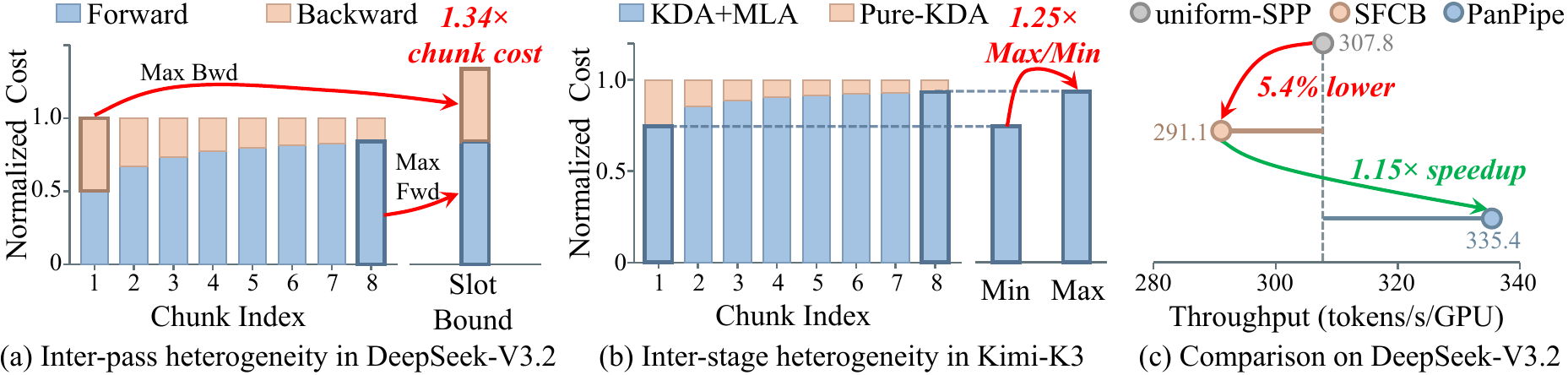}\vspace{-3mm}
  \caption{\textbf{Motivation of \method.} (a) and (b) illustrate inter-pass and inter-stage heterogeneity, which renders single-function cost balancing (SFCB) suboptimal and, as shown in (c), even slower than uniform partitioning at 512K on DeepSeek-V3.2. Here, pipeline and virtual pipeline degrees are four and two.}\vspace{-3mm}
  \label{fig:motivation}
\end{figure}

% To address this challenge, two complementary directions have been primarily explored. On the \textit{training-strategy} side, context parallelism~\cite{Ulysses} shards sequences across devices, reducing peak activation memory at the cost of heavy per-layer communication, whereas sequence pipeline parallelism (SPP)~\cite{TeraPipe, Seq1F1B} partitions each sequence into chunks scheduled as pipeline micro-batches, reducing both activation memory and pipeline bubbles. On the \textit{model-design} side, efficient attention mechanisms have been developed to replace standard dense attention. Specifically, sparse attention~\cite{NSA, DeepSeek-V3p2} restricts each query to a selected subset of keys, linear attention~\cite{GLA, GDN, KDA} compresses context into a fixed-size state, and hybrid models~\cite{Qwen3-Next, Kimi-K3} interleave multiple mechanisms across layers. These mechanisms and architectures reshape how a chunk's cost depends on its position and length, raising the question of \textit{whether existing SPP methods remain effective for modern LLMs}.

To alleviate the quadratic cost of standard dense attention, modern LLMs increasingly adopt efficient alternatives, including sparse attention~\cite{NSA, DeepSeek-V3p2} over a selected subset of keys, linear attention~\cite{GLA, GDN, KDA} with a fixed-size state, and hybrid models~\cite{Qwen3-Next, Kimi-K3} that interleave multiple mechanisms across layers. Yet architectural efficiency alone does not eliminate the severe activation-memory footprint of million-token training, which still demands long-context parallelism across distributed pipelines. Sequence pipeline parallelism (SPP)~\cite{TeraPipe, Seq1F1B} tackles this challenge by partitioning each sequence into chunks scheduled as pipeline micro-batches, reducing both peak activation memory and pipeline bubbles. However, existing SPP methods were built around dense attention, whereas these emerging architectures fundamentally reshape how a chunk's cost depends on its position and length, raising the question of \emph{whether existing SPP methods remain effective for modern LLMs}.

Unfortunately, the answer is largely negative. Most existing SPP approaches follow a single-function cost balancing (SFCB) strategy, which models chunk cost using a \textit{single} function, either derived from dense-attention FLOPs~\cite{Seq1F1B, SPPO} or fitted via per-model profiling~\cite{TeraPipe, Concertina}, and partitions the sequence to balance this cost across chunks. This implicitly assumes that a single, mechanism-specific cost function, up to a constant factor, governs both forward and backward passes across every pipeline stage. While this holds approximately for homogeneous dense-attention LLMs, modern LLMs with emerging attention mechanisms introduce diverse computational structures that give rise to \textit{cost heterogeneity}, undermining both the generality and effectiveness of existing SPP methods and yielding suboptimal partitions.

Specifically, this cost heterogeneity manifests along \textit{three} dimensions. First, \textit{inter-attention} heterogeneity arises because different attention mechanisms process preceding context through distinct computational patterns, \ie, dense attention attends to all preceding keys, sparse attention retains only the top-$K$ keys after scoring, and linear attention updates a fixed-size state. Consequently, chunk cost scales differently with position and length across mechanisms, making dense-attention formulas inaccurate and preventing mechanism-specific models from generalizing. Second, even within a single mechanism, \textit{inter-pass} heterogeneity arises when the forward and backward passes execute asymmetric computations. In DeepSeek Sparse Attention (DSA)~\cite{DeepSeek-V3p2}, for instance, the lightning indexer scores all preceding keys in the forward pass, causing forward cost to grow with chunk position, whereas backward operators access only the selected top-$K$ keys, making their cost scale primarily with chunk length. As shown in Figure~\ref{fig:motivation}(a), balancing total per-chunk cost therefore leaves later chunks forward-heavy and earlier, longer chunks backward-heavy. Third, even within a single model, \textit{inter-stage} heterogeneity arises when architectural designs such as hybrid attention layers and cross-layer index sharing give pipeline stages different computational compositions and hence distinct cost profiles. As a result, no single cost function can balance all stages simultaneously, leaving individual stages imbalanced as depicted in Figure~\ref{fig:motivation}(b). Owing to this cost heterogeneity, SFCB can even underperform naive uniform partitioning, \eg, achieving $5.4\%$ lower throughput on DeepSeek-V3.2 as shown in Figure~\ref{fig:motivation}(c).

Beyond breaking the single-function cost model, this cost heterogeneity also undermines the cost-balancing objective. Under 1F1B scheduling~\cite{1F1B}, iteration time is largely governed by the bottleneck slot duration in the steady phase, where each slot pairs the forward pass of one chunk with the backward pass of another. Accordingly, this slot duration is bounded by the maximum stage-wise sum of peak forward and peak backward chunk costs, rather than one chunk's total cost. When forward and backward costs are proportional across chunks and stages, their peaks coincide on the same chunk, making per-chunk cost balancing a valid surrogate for minimizing this bound. Under cost heterogeneity, however, these peaks can shift to different chunks. As shown in Figure~\ref{fig:motivation}(a), even when all chunks have identical total costs, pairing forward-heavy and backward-heavy chunks inflates the slot-duration bound to $1.34\times$ the balanced chunk cost. Thus, improving cost estimation alone is insufficient, and effective partitioning must instead \textit{directly minimize the slot-duration bound} using pass- and stage-specific chunk costs.

Building on these insights, we present \textbf{\method}, a framework that generalizes SPP across attention mechanisms. While obtaining these pass- and stage-specific costs appears to demand a separate cost model per architecture, we observe that this is unnecessary. Across a broad class of attention mechanisms, every such cost can be formulated as a linear combination of the same three basis terms, namely the number of query tokens and the numbers of causal query-key pairs before and after top-$K$ truncation. Only the coefficients vary with the attention mechanism, pass, and stage. We therefore propose a \textit{heterogeneity-aware generalized cost model} that converts each operator's FLOPs into execution time via its profiled throughput and aggregates the resulting times across operators sharing each basis term, so supporting a new mechanism requires only specifying its coefficients. Given these costs, we develop a \textit{slot-duration-oriented partition solver} to directly minimize the slot-duration bound. Because forward and backward peaks may occur on different chunks, extending an optimal prefix partition can be suboptimal for the full sequence. The solver therefore splits each stage's slot budget across passes, decoupling peak constraints into per-chunk budgets and yielding a bi-level search that finds an optimal partition for a given chunk count within a prescribed slot-duration tolerance. Finally, during training, an \textit{attention-mechanism-agnostic chunk scheduler} executes the resulting chunks by abstracting cross-chunk information as a prefix state, reducing mechanism-specific dependencies to a single partial order.

We evaluate \method on three models spanning the major attention families, \ie, DeepSeek-V3 with dense attention, DeepSeek-V3.2 with sparse attention, and Kimi-K3 with hybrid linear attention, at context lengths of up to 1M tokens. As shown in Figure~\ref{fig:lidar}, compared with Megatron~\cite{Megatron-LM}, \method achieves up to \textit{1.28$\times$, 1.45$\times$, and 1.28$\times$ speedup} and \textit{1.94$\times$, 2.15$\times$, and 1.98$\times$ peak memory reduction} on the three models, while enabling training in 18 long-context configurations where Megatron runs out of memory. Compared with its uniform variant \method-uniform, \method further delivers up to \textit{1.25$\times$, 1.12$\times$, and 1.30$\times$ speedup} on the three models, leading across all runnable 256K--1M settings. These results demonstrate the effectiveness of \method across modern LLMs with diverse attention mechanisms. 

In summary, we make the following contributions:
\begin{itemize}[itemsep=2pt]
    \item We reveal how the \textit{cost heterogeneity} of emerging attention mechanisms breaks the single-function cost-balancing paradigm of existing SPP methods, and present \textbf{\method}, a generalized SPP framework equipped with an attention-mechanism-agnostic chunk scheduler. 
    \item We propose a \textit{heterogeneity-aware generalized cost model} that formulates chunk costs as linear combinations of shared basis terms with pass- and stage-specific coefficients, subsuming existing single-function cost models as special cases.
    \item We design a \textit{slot-duration-oriented partition solver} that directly minimizes the slot-duration bound via budget-decoupled bi-level solving, combining bisection and branch-and-bound to find an optimal partition for any given chunk count within a prescribed slot-duration tolerance.
\end{itemize}

\section{Related Work}
\label{sec:related}
\vspace{-3mm}
\subsection{Attention Variants in Modern LLMs}\vspace{-2mm}
To overcome the quadratic cost of standard attention, modern LLMs adopt diverse efficient attention mechanisms, either using a single mechanism across all layers or interleaving multiple ones. We group them into three families according to their computational scaling and cross-chunk dependencies.

\noindent\textbf{Dense attention.}
Standard multi-head attention (MHA)~\cite{Transformer}, along with KV-cache-efficient variants such as multi-query attention (MQA)~\cite{MQA}, grouped-query attention (GQA)~\cite{GQA}, and multi-head latent attention (MLA)~\cite{DeepSeek-V2} as well as IO-aware kernels like FlashAttention~\cite{FlashAtt}, computes exact causal attention over all preceding keys. Although these designs reduce KV-cache size or memory IO, their attention computation still scales quadratically with sequence length in both forward and backward passes, and each chunk depends on preceding KV caches.

\noindent\textbf{Sparse attention.}
Sparse attention restricts each query to a subset of preceding keys, evolving from static position-driven patterns such as Sparse Transformer~\cite{SparseAtt}, Longformer~\cite{LongFormer}, and BigBird~\cite{BigBird} to dynamic, content-driven top-$K$ selection such as block-level native sparse attention (NSA)~\cite{NSA} and token-level DSA~\cite{DeepSeek-V3p2}. In DSA, a lightning indexer scores all preceding keys in the forward pass, whereas core attention and the backward operators access only the selected top-$K$ keys, introducing pronounced inter-pass asymmetry. Recent models further reduce indexing overhead via cross-layer index sharing and lower-cost indexing~\cite{GLM-5p2, LongCat-2p0}, which can yield distinct cost profiles across pipeline stages when indexer layers are unevenly distributed.

\noindent\textbf{Linear attention.}
Linear attention summarizes preceding context in a fixed-size recurrent state rather than an expanding KV cache, including gated decay in gated linear attention (GLA)~\cite{GLA} and delta-rule updates in gated DeltaNet (GDN)~\cite{GDN} and Kimi delta attention (KDA)~\cite{KDA}, yielding computation that scales linearly with chunk length. Because fixed-size state compression can limit long-range recall, modern LLMs such as Qwen3-Coder-Next~\cite{Qwen3-Next} and Kimi-K3~\cite{Kimi-K3} interleave linear layers with dense-attention layers, which can introduce inter-stage heterogeneity.

\vspace{-2mm}
\subsection{Sequence Pipeline Parallelism}
To scale pipeline parallelism to long-context LLM training, SPP splits each sequence into chunk-level micro-batches, reducing both peak activation memory and pipeline bubbles. This complements pipeline methods that keep each sequence intact, such as weight-passing schemes (WeiPipe~\cite{WeiPipe}, TawPipe~\cite{TawPipe}) and attention-parallel scheduling (HelixPipe~\cite{HelixPipe}). Existing SPP methods fall into two families based on how chunk boundaries are determined.

\noindent\textbf{Uniform partitioning.}
The simplest strategy splits a sequence into equal-length chunks, as in ChunkFlow~\cite{ChunkFlow} for variable-length packing. Because causal attention makes later chunks increasingly expensive, uniform partitioning induces load imbalance and pipeline bubbles. Follow-up works mitigate this imbalance through runtime scheduling rather than partitioning. SlimPipe~\cite{SlimPipe} exchanges attention context across devices, while MEPipe~\cite{MePipe} overlaps idle windows with fine-grained weight-gradient GEMMs. In all cases, the partition itself remains oblivious to chunk cost.

\noindent\textbf{Non-uniform partitioning.}
To address imbalance at the partition level, non-uniform methods estimate chunk costs and place boundaries accordingly. TeraPipe~\cite{TeraPipe} pioneers this direction for GPipe by fitting chunk forward latency and solving for boundaries that minimize total execution latency via dynamic programming. Seq1F1B~\cite{Seq1F1B} brings dense-attention analytical FLOPs balancing to the memory-efficient 1F1B schedule, and SPPO~\cite{SPPO} combines a similar FLOPs-balanced partition with adaptive CPU offloading. For variable-length data, Concertina~\cite{Concertina} builds a profiled compute-and-communication cost model, while SlimPack~\cite{SlimPack} equalizes FLOPs using separate forward and backward boundaries. Most closely related to our work, StateFlow~\cite{StateFlow} extends non-uniform partitioning to linear-softmax hybrid models by weighting FLOPs with global layer counts, interpolating and extrapolating between FLOP-balanced and equal-length boundaries, and profiling for the fastest memory-feasible configuration.

Despite these advances, existing non-uniform SPP methods remain limited in both cost modeling and partitioning objective. On the modeling side, analytical approaches rely on dense-attention formulas (or a fixed linear-softmax mixture in StateFlow) and do not generalize across attention mechanisms, while profiling-based methods require per-model fitting. Furthermore, nearly all methods apply a single cost function across passes and stages. StateFlow aggregates layer counts globally without distinguishing stage compositions, and SlimPack handles pass asymmetry only for dense attention via re-partitioning while treating all stages alike. On the optimization side, prior methods equalize per-chunk cost~\cite{Seq1F1B,SPPO,SlimPack}, optimize GPipe latency~\cite{TeraPipe}, or profile boundaries~\cite{StateFlow}, rather than minimizing the 1F1B slot-duration bound, potentially inflating it when inter-pass heterogeneity separates forward and backward peaks. In contrast, \method unifies chunk-cost modeling across mechanisms over shared basis terms with pass- and stage-specific coefficients, directly minimizes the 1F1B slot-duration bound via budget-decoupled bi-level solving, and executes the resulting partitions with an attention-mechanism-agnostic chunk scheduler supporting both KV-cache and recurrent-state dependencies.

\section{Method}
\label{sec:method}
\vspace{-2mm}
\subsection{Preliminaries and Problem Formulation}
\vspace{-2mm}
\label{sec:preliminaries}
Pipeline parallelism (PP)~\cite{Megatron-LM, Gpipe} splits LLMs into $P$ stages, each holding a contiguous block of layers. Under the mainstream 1F1B schedule~\cite{1F1B, DAPPLE}, each training iteration feeds a batch through the pipeline as a series of micro-batches, where each steady-phase time slot executes the forward pass of one micro-batch and the backward pass of another. Device idling during pipeline warm-up and cool-down, together with load imbalance across micro-batches, causes pipeline bubbles that lengthen each iteration.

Sequence pipeline parallelism (SPP)~\cite{TeraPipe, Seq1F1B} further splits each training sequence of $L$ tokens into $N$ chunks and treats each of them as a micro-batch. A partition is defined by the boundary vector $\bm{b}=(b_0, \dots, b_N)\in \mathbb{N}^{N+1}$ with $0=b_0<\dots<b_N=L$, where chunk $i \in \{0, \dots, N{-}1\}$ covers $[b_i,b_{i+1})$ of length $s_i=b_{i+1}-b_i$. In practice, valid boundaries must align with a hardware tile granularity $a>0$, \ie, $b_{i} \in a\mathbb{N}$, while each chunk length $s_i$ must be at least $s_{\min} \in a\mathbb{Z}_{>0}$ to sustain operator utilization and optionally at most $s_{\max}$ to bound peak activation memory. These constraints define the feasible partition set $\mathcal{F}_{N}$ for a given $N$, and the set of candidate chunk counts is $\mathcal{N} = \{N\in\mathbb{Z}_{\ge P}:\mathcal{F}_{N} \ne \varnothing \}$. The same partition $\bm{b}$ is used for all sequences throughout training. In an iteration with $M$ sequences, the pipeline processes $MN$ chunk-level micro-batches. Under negligible inter-stage communication, accounting for pipeline warm-up, cool-down, and intra-sequence dependencies, there exists a valid non-interleaved 1F1B schedule whose modeled iteration makespan is upper-bounded by $(MN+P+N-2)\,T_{\mathrm{slot}}(\bm{b})$, as proved in Proposition~\ref{prop:makespan} in the Appendix, where $T_{\mathrm{slot}}(\bm{b})$ denotes the time-slot duration bound under partition $\bm{b}$. Minimizing this modeled upper bound yields our optimization objective:
\begin{equation}
\label{eq:Problem}
\min_{N\in\mathcal{N},\,\bm{b}\in\mathcal{F}_N} (MN+P+N-2)\,T_{\mathrm{slot}}(\bm{b}).
\end{equation}
Under interleaved virtual pipeline parallelism (VPP), we retain the objective in Eq.~\ref{eq:Problem} and model $T_{\mathrm{slot}}(\mathbf b)$ at the physical-rank level, as detailed in Section~\ref{sec:solver}. 

\vspace{-2mm}
\subsection{Overall Framework}
\vspace{-2mm}

\begin{figure*}[t]
  \centering
  \includegraphics[width=0.98\linewidth]{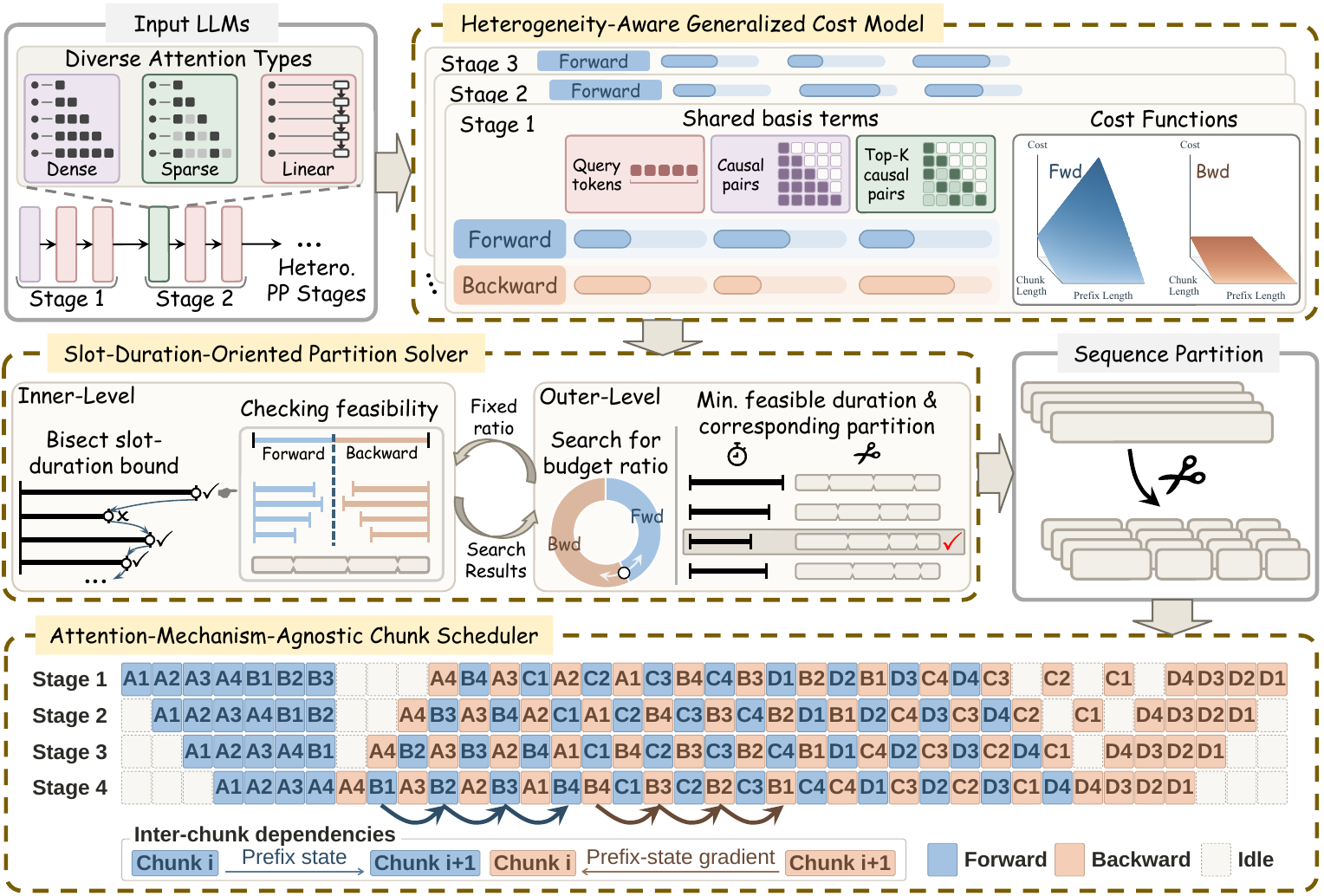}\vspace{-4.5mm}
  \caption{\textbf{Overall framework of \method.} Given an LLM with diverse attention mechanisms and heterogeneous pipeline stages, the heterogeneity-aware generalized cost model derives pass- and stage-specific chunk cost functions over shared basis terms, and the slot-duration-oriented partition solver computes an optimal partition within a prescribed tolerance for each candidate $N$ via bi-level search. The attention-mechanism-agnostic chunk scheduler then executes the resulting chunks under 1F1B by abstracting cross-chunk information as prefix states.}\vspace{-3.5mm}
  \label{fig:framework}
\end{figure*}

Figure~\ref{fig:framework} illustrates the overall framework of \method, which consists of three core components. Given a model and training settings such as the context length and parallel configuration, the heterogeneity-aware generalized cost model (HGCM) and the slot-duration-oriented partition solver (SDPS) run once before training to determine the partition $\bm b^\ast$. Specifically, HGCM models chunk cost across attention mechanisms as a non-negative linear combination of shared basis terms, capturing pass- and stage-level cost heterogeneity through coefficients derived from operator FLOPs and profiled throughput. Taking these pass- and stage-specific cost functions as input, SDPS computes an $\epsilon$-optimal partition for the slot-duration bound $T_{\mathrm{slot}}(\bm{b})$ at each candidate chunk count $N \in \mathcal{N}$ and selects the candidate partition $\bm{b}^{\ast}$ with the lowest objective value in Eq.~\ref{eq:Problem}. During training, the attention-mechanism-agnostic chunk scheduler (AMCS) splits each sequence according to $\bm b^\ast$ and schedules the resulting chunks under 1F1B. Since it reduces the cross-chunk dependencies of different attention mechanisms to a unified partial order, no mechanism-specific scheduling logic is required.

\vspace{-2mm}
\subsection{Heterogeneity-Aware Generalized Cost Model}
\vspace{-2mm}
HGCM unifies chunk-cost modeling across attention mechanisms as a non-negative linear combination of shared basis terms plus a fixed overhead, using pass- and stage-specific coefficients to capture cost heterogeneity across mechanisms, passes, and stages.

\noindent\textbf{Generalized basis terms.}
Across modern LLMs employing diverse attention mechanisms, the computational cost of each operator on a given chunk scales with one of three quantities, namely the number of query tokens and the numbers of causal query-key pairs before and after top-$K$ truncation. For chunk $i$ under partition $\bm{b}$, we represent these quantities with \textit{basis terms} $\bm{\phi}_{i}(\bm{b}) = (\phi_{1, i}(\bm{b}), \phi_{2, i}(\bm{b}), \phi_{3, i}(\bm{b}))^{\top}$ shared across all passes and stages:
\begin{equation}
\label{Eq:Basis_Terms}
\begin{aligned}
    % \phi_{1, i}(\bm{b}) & = b_{i+1} - b_{i}, \quad \phi_{2, i}(\bm{b}) = \sum\nolimits_{t=b_i}^{b_{i+1}-1}(t+1), \\
    % \phi_{3, i}(\bm{b}) &= \sum\nolimits_{t=b_i}^{b_{i+1}-1}\min(K, t+1).
    \phi_{1, i}(\bm{b}) = b_{i+1} - b_{i}, \quad\quad \phi_{2, i}(\bm{b}) = \sum\nolimits_{t=b_i}^{b_{i+1}-1}(t+1), \quad\quad \phi_{3, i}(\bm{b}) = \sum\nolimits_{t=b_i}^{b_{i+1}-1}\min(K, t+1).
\end{aligned}
\end{equation}
Taking core attention as an example, a query token in chunk $i$ at global position $t$ attends to $t+1$ keys in dense attention, $\min(K, t+1)$ keys in sparse attention, or a fixed-size state in linear attention, resulting in chunk costs proportional to $\phi_{2,i}$, $\phi_{3,i}$, and $\phi_{1,i}$, respectively. Other operators also scale with one of these terms. Specifically, token-wise operators, \eg, linear projections and FFNs, scale with $\phi_{1,i}$, whereas the lightning indexer of DSA scores all preceding keys in the forward pass and restricts its backward gradient to the selected top-$K$ keys, scaling with $\phi_{2,i}$ and $\phi_{3,i}$, respectively. 

\noindent\textbf{Heterogeneity-aware combination.}
The cost of a chunk comprises the total execution time of its operators and a fixed per-chunk overhead. By grouping operators that scale with the same basis term, we express the cost of chunk $i$ in pass $q\in\{\mathrm{fw},\mathrm{bw}\}$ on stage $p \in \{1, 2, \dots, P\}$ as follows: 
\begin{equation}
\label{eq:Chunk_Cost}
\begin{aligned}
    T^{q}_{p,i}(\bm{b}) &= \omega^{q}_{p} + (\bm{c}^{q}_{p})^{\top}\bm{\phi}_{i}(\bm{b}), \quad \bm{c}^{q}_{p} \ge \bm{0},
\end{aligned}
\end{equation}
where $\omega^{q}_{p}$ is the measured per-chunk overhead, and $\bm{c}^{q}_{p} = (c^{q}_{p,1}, c^{q}_{p,2}, c^{q}_{p,3})^{\top}$ is the corresponding coefficient vector. To account for differences in operator efficiency, we convert the FLOPs of each operator $o$ into execution time using its profiled throughput $\eta_{o}$ in FLOPs per second: 
\begin{equation}
\label{eq:Coefficients}
\begin{aligned}
c^{q}_{p,m}=\sum\nolimits_{o\in\mathcal{O}(p,q,m)} \frac{f_{o}}{\eta_{o}}, \quad m=1,2,3.
\end{aligned}
\end{equation}
Here, $\mathcal{O}(p,q,m)$ is the set of operators in pass $q$ on stage $p$ scaling with $\phi_{m,i}$, and $f_{o}$ denotes the FLOPs of operator $o$ per unit of its basis term, \ie, per query token or per query-key pair. Under recomputation, $\mathcal{O}(p, \mathrm{bw}, m)$ also contains all replayed forward operators, including the lightning indexer in DSA.

In this formulation, $\bm{\phi}_{i}(\bm{b})$ isolates the dependence on chunk position and length, whereas $\bm{c}^{q}_{p}$ governs how chunk cost scales across mechanisms, passes, and stages. Specifically, different attention mechanisms activate different basis terms in $\bm{c}^{q}_{p}$, asymmetric forward-backward operators (\eg, the lightning indexer in DSA) shift the active terms between $\bm{c}^{\mathrm{fw}}_{p}$ and $\bm{c}^{\mathrm{bw}}_{p}$, and stage-varying architectures (\eg, cross-layer index sharing and hybrid attention layers) vary $\bm{c}^{q}_{p}$ across $p$. Within a model, both inter-pass and inter-stage heterogeneity therefore reduce to non-proportionality among $\{\bm{c}^{q}_{p}\}$, with most existing single-function SPP methods as the special case where all $\bm{c}^{q}_{p}$ are proportional (see Appendix~\ref{sec:appendix_proofs}).

\vspace{-2mm}
\subsection{Slot-Duration-Oriented Partition Solver}
\label{sec:solver}
\vspace{-2mm}
\noindent\textbf{Slot-duration objective.}
For a fixed $N$, Eq.~\ref{eq:Problem} reduces to minimizing the slot-duration bound $T_{\mathrm{slot}}$. Most prior approaches approximate this objective by balancing the total cost of each chunk. Under inter-pass heterogeneity, however, per-chunk balancing need not be optimal because forward and backward peaks may occur on different chunks within the same 1F1B slot. We therefore minimize $T_{\mathrm{slot}}$ directly, formulating it as the maximum stage-wise sum of peak forward and peak backward chunk costs to also account for inter-stage heterogeneity:
\begin{equation}
\label{eq:Objective}
\bm{b}^{\ast}_{N} = \operatornamewithlimits{arg\,min}_{\bm{b}\in\mathcal{F}_{N}}\, T_{\mathrm{slot}}(\bm{b}), \quad \text{where}\;\; T_{\mathrm{slot}}(\bm{b}) = \max_{p}\left(\max_{i}\,T^{\mathrm{fw}}_{p,i}(\bm{b}) + \max_{i}\,T^{\mathrm{bw}}_{p,i}(\bm{b})\right).
\end{equation}

\noindent\textbf{Budget-decoupled reformulation.}
Directly solving Eq.~\ref{eq:Objective} is challenging because each stage sums two pass peaks that may occur on different chunks. Whether a prefix's forward or backward peak enters the stage sum depends on the peaks incurred by the remaining suffix, so an optimal prefix partition cannot simply be extended to the full sequence. To decouple these global peak constraints into local per-chunk budgets, we split a slot-duration budget $\bar{T}$ between the two passes via stage-specific fractions $\bm{r} \in [0, 1]^{P}$, allocating $r_p \bar{T}$ and $(1 - r_p)\bar{T}$ to the forward and backward passes at stage $p$. For fixed $\bm{r}$, we seek the smallest $\bar{T}$ for which there exists a valid partition $\bm{b} \in \mathcal{F}_{N}$ satisfying all per-chunk pass budgets:
\begin{equation}
\label{eq:Inner}
T^{\ast}_{N}(\bm{r}) = \min_{\bm{b}\in\mathcal{F}_{N},\,\bar{T} \ge 0} \bar{T} \;\;  \mathrm{s.t.} \;\; T^{\mathrm{fw}}_{p,i}(\bm{b}) \le r_p \bar{T}, \;\; T^{\mathrm{bw}}_{p,i}(\bm{b}) \le (1 - r_p) \bar{T}, \;\; \forall p, i,
\end{equation}
with $\bm{b}_{N}(\bm{r}) \in \mathcal{F}_{N}$ denoting a partition that attains $T^{\ast}_{N}(\bm{r})$ when feasible. Optimizing Eq.~\ref{eq:Inner} over $\bm{r}$ preserves the exact optimal value of Eq.~\ref{eq:Objective} (as proved in Proposition~\ref{thm:bi_level_equiv} in the Appendix), yielding
\begin{equation}
\label{eq:Outer}
\bm{b}^{\ast}_{N} = \bm{b}_{N}(\bm{r}^{\ast}_{N}), \quad \bm{r}^{\ast}_{N} = \operatornamewithlimits{arg\,min}_{\bm{r}\in [0, 1]^{P}}\,T^{\ast}_{N}(\bm{r}).
\end{equation}
This naturally defines a bi-level solver for Eqs.~\ref{eq:Inner} and~\ref{eq:Outer}, whose outer search (Eq.~\ref{eq:Outer}, Algorithm~\ref{alg:outer}) and inner solve (Eq.~\ref{eq:Inner}, Algorithm~\ref{alg:inner}) are summarized in the Appendix.

\noindent\textbf{Bi-level partition solving.}
At the inner level, increasing $\bar{T}$ relaxes all pass constraints in Eq.~\ref{eq:Inner} and preserves feasibility, so we can bracket any finite $T^{\ast}_{N}(\bm{r})$ by bisection. Given a trial $\bar{T}$, each chunk can be checked independently against its pass budgets. We therefore propagate the set of prefix endpoints $\mathcal{R}_j$ reachable using $j$ valid chunks, starting from $\mathcal{R}_0=\{0\}$. Under HGCM ($\bm{c}^{q}_{p} \ge \bm{0}$), chunk costs are non-decreasing in length and position. As a result, each $\mathcal{R}_j$ is either empty or a contiguous interval on the tile-aligned grid (Proposition~\ref{prop:interval_prop} in the Appendix), so we only need to track its endpoints rather than individual grid points. At each step, the left endpoint advances by $s_{\min}$. Because chunk cost increases monotonically with the right endpoint, the new right endpoint is located on the grid via binary search rather than linear scanning, and $\bar{T}$ is feasible if and only if $L \in \mathcal{R}_N$. At the final feasible upper endpoint $\bar{T}_{\mathrm{hi}}$, we recompute the reachable intervals and backtrack from $b_N = L$ to recover a partition whose required budget is within $\delta_{\mathrm{in}}$ of the optimum for the given pass ratios.

At the outer level, we solve Eq.~\ref{eq:Outer} over $[0, 1]^{P}$ via best-first branch-and-bound, maintaining a priority queue of active boxes $[\bm{l}, \bm{u}] \subseteq [0, 1]^{P}$. For any positive-width box $[\bm{l}, \bm{u}]$ generated by the search, solving at its midpoint $(\bm{l}+\bm{u})/2$ yields a feasible partition. Meanwhile, replacing $(r_p, 1-r_p)$ in Eq.~\ref{eq:Inner} with the box-wise maxima $(u_p, 1-l_p)$ relaxes all pass budgets simultaneously (since $r_p \le u_p$ and $1 - r_p \le 1 - l_p$ for all $\bm{r} \in [\bm{l}, \bm{u}]$), so the inner solver returns the lower bisection endpoint as a certified lower bound that never exceeds the best slot duration achievable in $[\bm{l}, \bm{u}]$. We initialize the best-known slot duration from the midpoint of $[0, 1]^{P}$ and push $[0, 1]^{P}$ with its relaxed value into the queue. In each step, we pop the active box with the smallest relaxed value and terminate if the gap to the best-known slot duration is at most $\epsilon$. Otherwise, we bisect the box along its longest edge into two sub-boxes. Any sub-box whose relaxed value fails to beat the best-known slot duration by more than $\epsilon$ is pruned immediately. For each remaining sub-box, we evaluate its midpoint with the inner solver to update the best-known slot duration and push the sub-box into the queue. Under the assumptions of Proposition~\ref{prop:bnb_correctness} in the Appendix, for any outer tolerance $\epsilon > 0$ and inner bisection tolerance $\delta_{\mathrm{in}}$ satisfying $0 < \delta_{\mathrm{in}} < \epsilon/2$, this search terminates in finite steps with an $\epsilon$-optimal partition. Crucially, stages sharing identical cost parameters $(\omega_p^q, \bm{c}_p^q)$ share a single ratio variable, reducing the outer search dimension from $P$ to the number of distinct stage profiles $P_{\mathrm{eff}} \le P$ (e.g., $P_{\mathrm{eff}} = 1$ for homogeneous stages). Under interleaved VPP, each physical rank $p$ hosts virtual stages $\mathcal{V}_p$ modeled individually by Eq.~\ref{eq:Chunk_Cost}. Defining $T^{q}_{p,i}(\bm{b}) = \max_{v \in \mathcal{V}_p} T^{q}_{v,i}(\bm{b})$ in Eqs.~\ref{eq:Objective}--\ref{eq:Inner} allows co-located virtual stages to share $r_p$ without increasing the search dimension.

Finally, using the $\epsilon$-optimal partition $\bm{b}^{\ast}_{N}$ for each candidate $N \in \mathcal{N}$, we select the partition with the lowest objective value in Eq.~\ref{eq:Problem}:
\begin{equation}
\label{eq:Select_N}
\bm{b}^{\ast} = \bm{b}^{\ast}_{N^{\ast}}, \quad N^{\ast} = \operatornamewithlimits{arg\,min}_{N\in\mathcal{N}}\,(MN+P+N-2)\,T_{\mathrm{slot}}(\bm{b}^{\ast}_{N}).
\end{equation}

\vspace{-5mm}
\subsection{Attention-Mechanism-Agnostic Chunk Scheduler}
\vspace{-2mm}
Given the partition $\bm{b}^{\ast}$, AMCS schedules chunks under 1F1B while preserving the dependencies of the underlying attention mechanism. In particular, dense and sparse attention retain KV caches, whereas linear attention propagates a recurrent state. By abstracting both representations as a \textit{prefix state}, AMCS reduces their causal dependencies to a common partial order.

Specifically, denoting the execution of chunk $i$ in pass $q$ on stage $p$ as $\mathrm{E}^{q}_{p,i}$, we impose the following constraints within each sequence whenever neighboring indices exist: 
\begin{equation}
\label{eq:Scheduler}
% \begin{gathered}
\mathrm{E}^{\mathrm{fw}}_{p-1,i} \prec \mathrm{E}^{\mathrm{fw}}_{p,i}, \quad\quad \mathrm{E}^{\mathrm{fw}}_{p,i-1} \prec \mathrm{E}^{\mathrm{fw}}_{p,i}, \quad\quad \mathrm{E}^{\mathrm{fw}}_{p,i} \prec \mathrm{E}^{\mathrm{bw}}_{p,i}, \quad\quad \mathrm{E}^{\mathrm{bw}}_{p,i} \prec \mathrm{E}^{\mathrm{bw}}_{p-1,i}, \quad\quad \mathrm{E}^{\mathrm{bw}}_{p,i} \prec \mathrm{E}^{\mathrm{bw}}_{p,i-1}.
% \end{gathered}
\end{equation}
Here, $\prec$ indicates that the preceding task must complete before the succeeding task starts. In Eq.~\ref{eq:Scheduler}, the first two constraints encode forward dependencies on the activations from the preceding stage and the prefix state from the preceding chunk, respectively. The third constraint requires the forward pass of each chunk to precede its backward pass. The last two constraints impose reverse stage and chunk order on backward execution, ensuring that activation gradients from later stages and prefix-state gradients from later chunks are available before the corresponding backward tasks execute.

At runtime, a task becomes eligible only after its predecessors have completed and its required inputs are available. The warm-up phase executes forward chunks until backward execution can begin from the last chunk of the first sequence. The steady phase interleaves forward and backward chunks under 1F1B, followed by the cool-down phase that drains the remaining backward tasks. Mechanism-specific operators handle prefix-state updates and gradient accumulation, while AMCS applies the same dependency checks across attention mechanisms. To preserve training equivalence under unequal chunk lengths, losses are summed across chunks and normalized by the total number of valid tokens, with prefix-state gradients propagated across chunk boundaries.

\vspace{-3mm}
\section{Experiments}
\label{sec:exp}
\newcolumntype{C}[1]{>{\centering\arraybackslash}p{#1}}
\newcolumntype{G}[1]{>{\centering\arraybackslash\leavevmode\color{black!65}}p{#1}}
\definecolor{panpipebg}{HTML}{EBF4F7}
\definecolor{mygray}{HTML}{F3F4F6}
\newcommand{\pp}{\cellcolor{panpipebg}}
% ============================================================================
\begin{table*}[t]
\centering
\caption{\textbf{End-to-end training throughput and peak memory across models with different attention mechanisms, model sizes, and context lengths.} The best throughput in each configuration is shown in \textbf{bold}. `OOM' denotes that the training failed due to out-of-memory.}\vspace{-1mm}
\label{tab:MainResults}
\vspace{0.3em}
\setlength{\tabcolsep}{3.5pt}
\renewcommand{\arraystretch}{1.08}
\footnotesize
\begin{tabular}{c l l *{5}{C{1.05cm}} *{5}{G{0.78cm}}}
\toprule
\multirow{2}{*}[-2.5pt]{\textbf{Model}} & \multirow{2}{*}[-2.5pt]{\textbf{Size}} & \multirow{2}{*}[-2.5pt]{\textbf{\tabincell{l}{Method / \\ Framework}}}
  & \multicolumn{5}{c}{\textbf{Throughput $\uparrow$ (tokens/s/GPU)}}
  & \multicolumn{5}{c}{\textbf{\color{black!75}Peak Memory $\downarrow$ (GB)}} \\
\cmidrule(lr){4-8} \cmidrule(lr){9-13}
  & & & 64K & 128K & 256K & 512K & 1M & 64K & 128K & 256K & 512K & 1M \\
\midrule
% -------------------- DeepSeek-V3 (Dense) --------------------
\multirow{9}{*}[-4.5pt]{\rotatebox[origin=c]{90}{\shortstack[c]{DeepSeek-V3\\(\textit{Dense})}}}
  & \multirow{3}{*}{3B}
    & Megatron & 1108.2 & 690.4 & OOM & OOM & OOM & 30.7 & 51.7 & OOM & OOM & OOM \\
  & & \method-uniform     & 1129.5 & 731.5 & 418.2 & 218.7 & OOM & 19.9 & 26.7 & 38.3 & 63.2 & OOM \\
  & & \pp\method  & \pp\textbf{1209.2} & \pp\textbf{808.2} & \pp\textbf{484.9} & \pp\textbf{266.9} & \pp OOM & \pp21.6 & \pp26.7 & \pp40.7 & \pp69.6 & \pp OOM \\
\cmidrule(lr){2-13}
  & \multirow{3}{*}{15B}
    & Megatron & 1224.6 & 788.3 & 546.3 & OOM & OOM & 30.7 & 40.2 & 64.6 & OOM & OOM \\
  & & \method-uniform     & \textbf{1333.8} & 836.9 & 494.0 & 273.3 & 138.1 & 25.1 & 28.6 & 35.1 & 47.3 & 69.1 \\
  & & \pp\method  & \pp1238.2 & \pp\textbf{956.2} & \pp\textbf{601.7} & \pp\textbf{329.8} & \pp\textbf{171.8} & \pp25.8 & \pp30.1 & \pp37.7 & \pp49.6 & \pp78.6 \\
\cmidrule(lr){2-13}
  & \multirow{3}{*}{30B}
    & Megatron & \textbf{724.0} & 479.0 & 301.0 & 164.9 & OOM & 29.4 & 35.8 & 47.8 & 71.1 & OOM \\
  & & \method-uniform     & 709.9 & 509.4 & 300.3 & 172.7 & 88.5 & 25.1 & 27.3 & 31.1 & 39.8 & 58.9 \\
  & & \pp\method  & \pp679.3 & \pp\textbf{575.0} & \pp\textbf{362.8} & \pp\textbf{211.3} & \pp\textbf{110.6} & \pp25.6 & \pp28.2 & \pp32.8 & \pp43.2 & \pp65.9 \\
\midrule
% -------------------- DeepSeek-V3.2 (Sparse) --------------------
\multirow{9}{*}[-4.5pt]{\rotatebox[origin=c]{90}{\shortstack[c]{DeepSeek-V3.2\\(\textit{Sparse})}}}
  & \multirow{3}{*}{3B}
    & Megatron & 496.4 & 382.2 & OOM & OOM & OOM & 28.5 & 54.9 & OOM & OOM & OOM \\
  & & \method-uniform     & 660.4 & 532.1 & 387.7 & 294.7 & OOM & 12.5 & 22.9 & 56.8 & 62.1 & OOM \\
  & & \pp\method  & \pp\textbf{676.1} & \pp\textbf{553.2} & \pp\textbf{419.3} & \pp\textbf{320.0} & \pp OOM & \pp13.4 & \pp26.4 & \pp55.2 & \pp66.7 & \pp OOM \\
\cmidrule(lr){2-13}
  & \multirow{3}{*}{15B}
    & Megatron & 621.3 & 494.9 & OOM & OOM & OOM & 15.4 & 29.4 & OOM & OOM & OOM \\
  & & \method-uniform     & 696.2 & 593.8 & 451.8 & 307.8 & 194.9 & 12.5 & 16.0 & 32.4 & 53.4 & 62.7 \\
  & & \pp\method  & \pp\textbf{703.8} & \pp\textbf{614.6} & \pp\textbf{472.7} & \pp\textbf{335.4} & \pp\textbf{207.6} & \pp12.7 & \pp15.8 & \pp30.0 & \pp49.0 & \pp56.2 \\
\cmidrule(lr){2-13}
  & \multirow{3}{*}{30B}
    & Megatron & 312.7 & 311.9 & 240.9 & OOM & OOM & 12.7 & 19.6 & 47.5 & OOM & OOM \\
  & & \method-uniform     & \textbf{424.2} & \textbf{383.4} & 333.5 & 238.0 & 164.9 & 12.6 & 13.7 & 22.7 & 53.7 & 58.2 \\
  & & \pp\method  & \pp407.5 & \pp377.0 & \pp\textbf{338.0} & \pp\textbf{253.7} & \pp\textbf{183.9} & \pp12.7 & \pp14.0 & \pp22.1 & \pp48.0 & \pp62.2 \\
\midrule
% -------------------- Kimi-K3 (Hybrid Linear) --------------------
\multirow{9}{*}[-4.5pt]{\rotatebox[origin=c]{90}{\shortstack[c]{Kimi-K3\\(\textit{Hybrid Linear})}}}
  & \multirow{3}{*}{3B}
    & Megatron & 1577.1 & 1223.2 & OOM & OOM & OOM & 37.5 & 64.2 & OOM & OOM & OOM \\
  & & \method-uniform     & \textbf{1865.5} & 1465.1 & 1003.6 & 688.7 & OOM & 19.6 & 28.2 & 44.4 & 61.2 & OOM \\
  & & \pp\method  & \pp1787.6 & \pp\textbf{1570.4} & \pp\textbf{1204.6} & \pp\textbf{881.6} & \pp OOM & \pp21.6 & \pp32.4 & \pp56.8 & \pp75.9 & \pp OOM \\
\cmidrule(lr){2-13}
  & \multirow{3}{*}{15B}
    & Megatron & 1221.3 & 1212.8 & 1159.8 & OOM & OOM & 42.3 & 58.5 & 79.3 & OOM & OOM \\
  & & \method-uniform     & \textbf{1354.5} & 1323.3 & 1098.3 & 744.4 & 419.1 & 31.3 & 34.9 & 45.3 & 48.4 & 72.7 \\
  & & \pp\method  & \pp1258.9 & \pp\textbf{1340.4} & \pp\textbf{1331.9} & \pp\textbf{956.7} & \pp\textbf{511.6} & \pp31.8 & \pp37.0 & \pp52.7 & \pp63.8 & \pp73.3 \\
\cmidrule(lr){2-13}
  & \multirow{3}{*}{30B}
    & Megatron & 722.0 & 705.4 & 617.0 & OOM & OOM & 39.8 & 52.1 & 71.6 & OOM & OOM \\
  & & \method-uniform     & \textbf{868.4} & 890.2 & 710.0 & 535.7 & 316.1 & 30.9 & 34.1 & 40.9 & 43.7 & 57.6 \\
  & & \pp\method  & \pp773.4 & \pp\textbf{890.4} & \pp\textbf{747.7} & \pp\textbf{645.7} & \pp\textbf{410.6} & \pp31.3 & \pp36.8 & \pp45.7 & \pp54.4 & \pp72.6 \\
\bottomrule
\end{tabular}
\vspace{-4mm}
\end{table*}

\vspace{-2mm}\subsection{Experimental Setup}\vspace{-2mm}
% 1. Naive SPP 下，N 是否其实会有更优的取值？
% 2. 要补充的其他方法：SFCB SPP (Single-Function Cost Balancing), SP方法或CP方法
\noindent\textbf{Experimental configurations.}
We evaluate \method on three model architectures, \ie, DeepSeek-V3, DeepSeek-V3.2, and Kimi-K3, built on dense, sparse, and hybrid linear attention, respectively. For each architecture, we evaluate three model sizes (3B, 15B, and 30B parameters) across five context lengths (64K, 128K, 256K, 512K, and 1M tokens), covering \textbf{45 configurations}. Experiments are run on 8, 16, and 32 NVIDIA A800 80GB GPUs for the 3B, 15B, and 30B models, with PP${=}4$ and TP${=}2, 4, 8$, respectively. Unless otherwise specified, all runs use BF16, full activation recomputation, and a micro-batch size of one sequence. More implementation details are provided in Appendix~\ref{sec:appendix_implementation}. 

\begin{figure}[!t]
  \centering
  \includegraphics[width=0.99\linewidth]{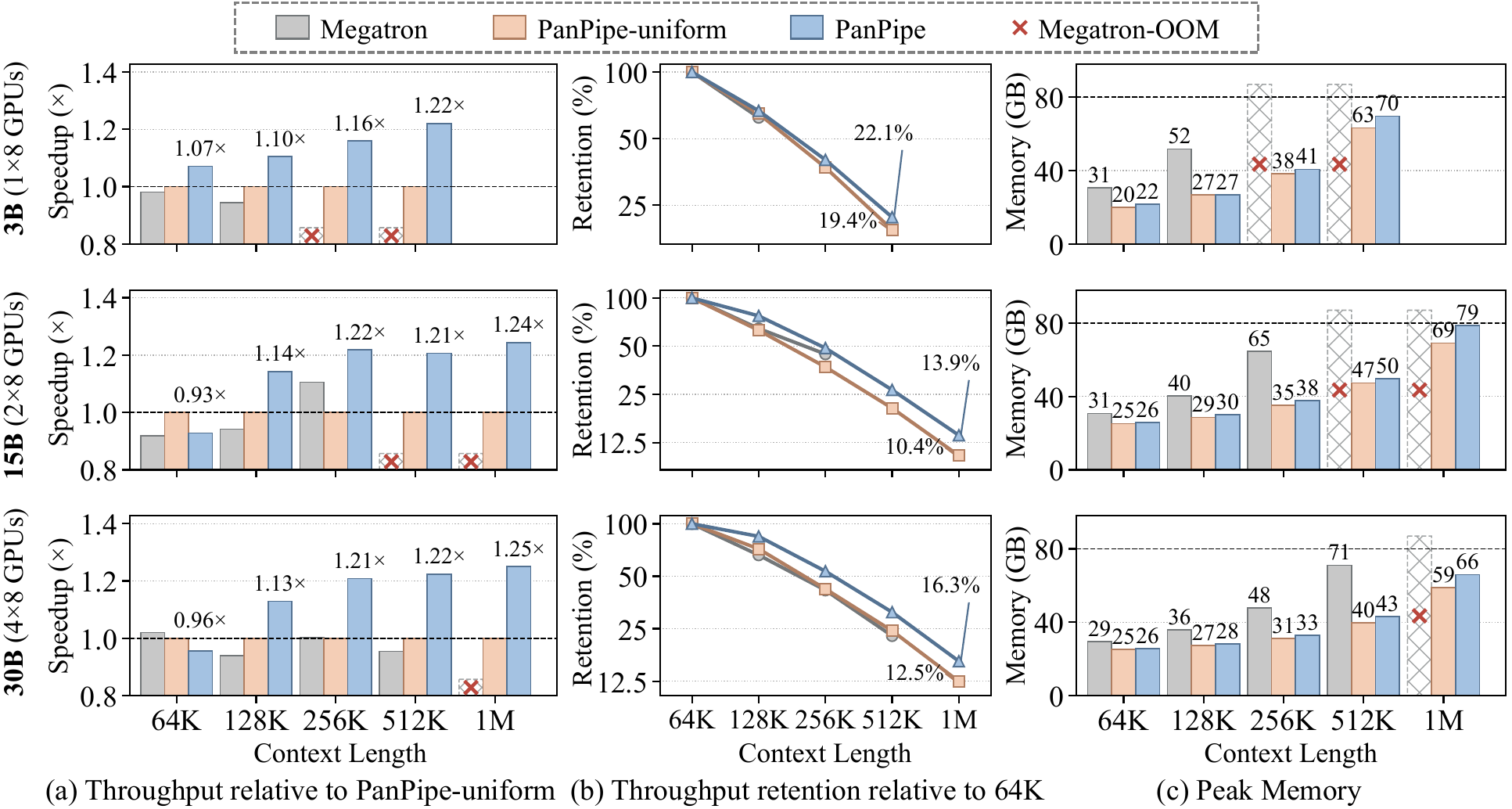}\vspace{-4mm}
  \caption{\textbf{Comparison on DeepSeek-V3 across context lengths.} (a) Throughput relative to \method-uniform. (b) Throughput retention relative to 64K, shown on a logarithmic scale. (c) Peak memory.}
  \label{fig:speedup1}
  \vspace{2mm}
  \includegraphics[width=0.99\linewidth]{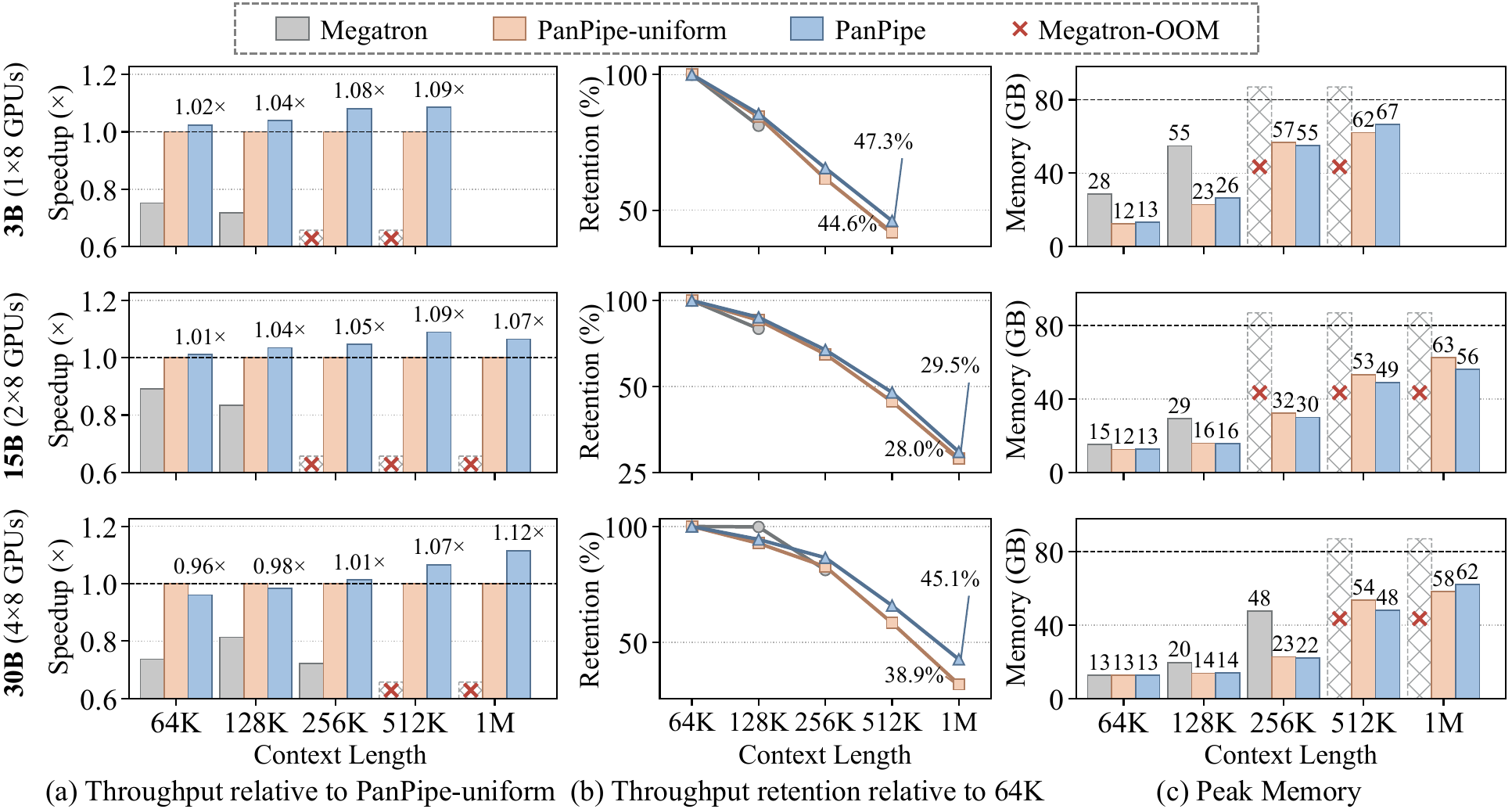}\vspace{-4mm}
  \caption{\textbf{Comparison on DeepSeek-V3.2 across context lengths.} (a) Throughput relative to \method-uniform. (b) Throughput retention relative to 64K, shown on a logarithmic scale. (c) Peak memory.}\vspace{-4mm}
  \label{fig:speedup2}
\end{figure}
\begin{figure}[!t]
  \centering
  \includegraphics[width=0.99\linewidth]{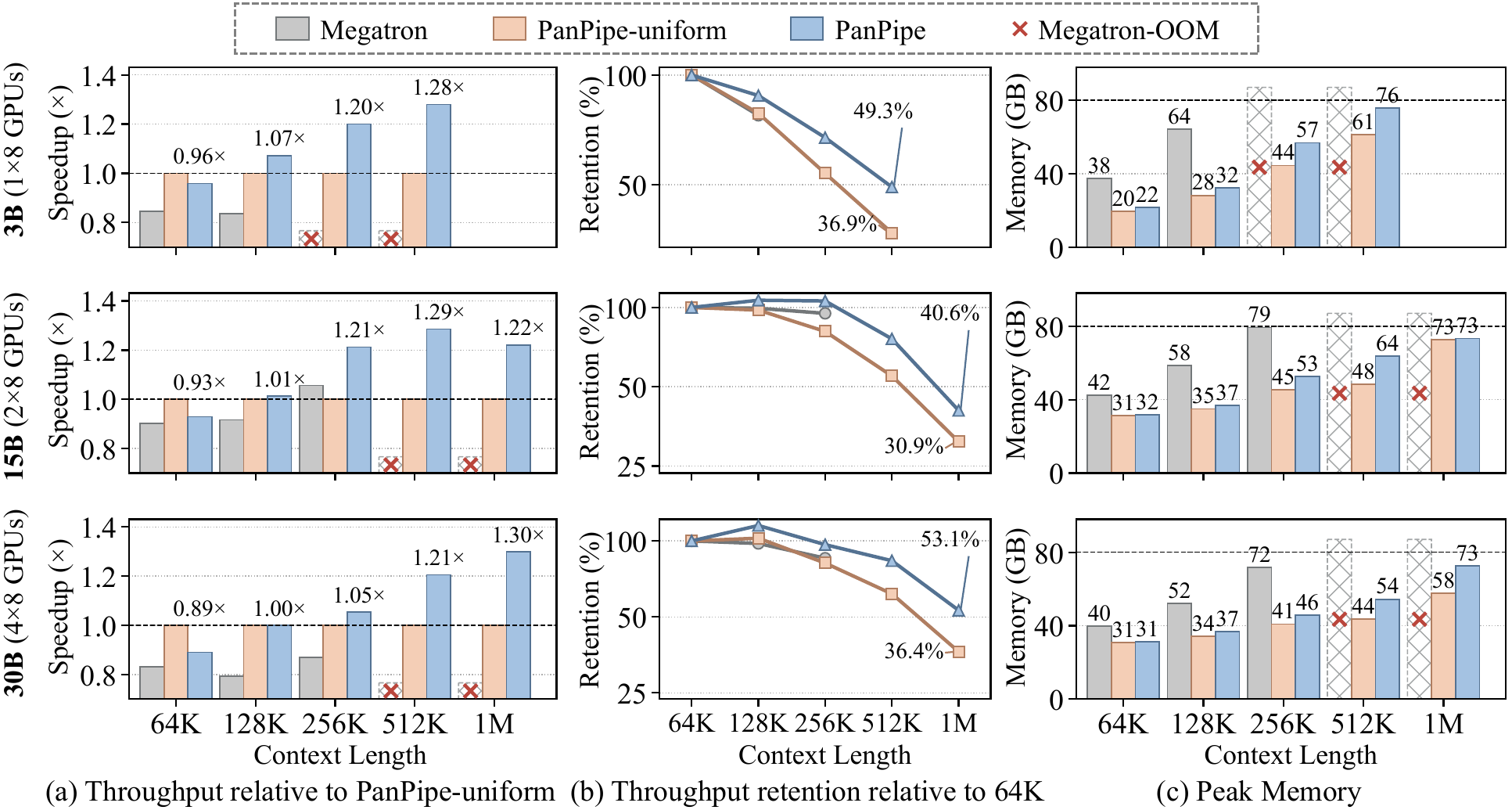}\vspace{-4mm}
  \caption{\textbf{Comparison on Kimi-K3 across context lengths.} (a) Throughput relative to \method-uniform. (b) Throughput retention relative to 64K, shown on a logarithmic scale. (c) Peak memory.}\vspace{-4mm}
  \label{fig:speedup3}
\end{figure}

\noindent\textbf{Baselines and metrics.}
We compare \method against Megatron~\cite{Megatron-LM}, which schedules each full sequence as a single micro-batch, and \method-uniform, a simplified variant of \method that adopts equal-length partition and are executed under the proposed chunk scheduler. In each configuration, \method-uniform and \method use the same chunk count $N$ with different chunk boundaries. We report \textbf{training throughput} (tokens/s/GPU) and \textbf{peak memory} (GB) over full forward-backward iterations as metrics to compare the efficiency of different approaches. 

\vspace{-2mm}
\subsection{Main Results}
\vspace{-2mm}
\label{sec:main_results}

Table~\ref{tab:MainResults} reports training throughput and peak memory across all 45 configurations, and Figures~\ref{fig:speedup1}--\ref{fig:speedup3} visualize per-model comparisons across context lengths on DeepSeek-V3, DeepSeek-V3.2, and Kimi-K3, respectively. Each figure plots throughput relative to \method-uniform, throughput retention relative to 64K, and peak memory, illustrating both achievable speedups and long-context scaling stability.
Overall, \method improves throughput over Megatron in \textit{23 of the 24 runnable settings} without exceeding its peak memory, and \textit{enables training in 18 configurations} where Megatron runs out of memory. Compared with \method-uniform, \method improves throughput in 35 of the 42 runnable settings and in \textit{all 24 settings from 256K to 1M}, with gains generally widening at longer contexts. These results confirm the effectiveness and generality of \method across attention mechanisms.

\noindent\textbf{Dense attention model.}
On DeepSeek-V3 with dense attention, \method achieves up to $1.28\times$ speedup and $1.94\times$ peak memory reduction over Megatron. As shown in Figure~\ref{fig:speedup1}(a), \method outperforms \method-uniform from 128K onward across all model sizes, as well as at 64K on 3B, reaching $1.25\times$ at 1M on the 30B model. Figure~\ref{fig:speedup1}(b) further shows that as context length scales, \method exhibits a milder throughput drop than \method-uniform, retaining $13.9\%$ and $16.3\%$ of its 64K throughput at 1M on the 15B and 30B models versus $10.4\%$ and $12.5\%$ for \method-uniform. Since dense attention increasingly dominates chunk cost at longer contexts, equal-length chunks suffer severe load imbalance, which \method mitigates through non-uniform partitioning.

\noindent\textbf{Sparse attention model.}
On DeepSeek-V3.2 with sparse attention, \method delivers up to $1.45\times$ speedup and $2.15\times$ peak memory reduction over Megatron, outperforms \method-uniform across all 256K--1M settings by up to $1.12\times$, and improves 1M throughput retention on the 30B model from $38.9\%$ to $45.1\%$ as shown in Figure~\ref{fig:speedup2}(b). Notably, as depicted in Figure~\ref{fig:speedup2}(c), \method also achieves lower peak memory than \method-uniform in seven settings, saving up to $6.5$\,GB at 1M on the 15B model. Under dense and hybrid linear attention, peak memory is governed by the longest leading chunks. In DSA, however, the lightning indexer materializes scores over all preceding keys, shifting the memory bottleneck under \method-uniform to the trailing chunk, which \method shrinks by shortening later chunks.

\noindent\textbf{Hybrid linear attention model.}
On Kimi-K3 based on linear and dense attention, \method achieves up to $1.28\times$ speedup and $1.98\times$ peak memory reduction over Megatron, and outperforms \method-uniform by up to $1.30\times$. As shown in Figure~\ref{fig:speedup3}(b), \method retains $40.6\%$ and $53.1\%$ of its 64K throughput at 1M on the 15B and 30B models, compared with $30.9\%$ and $36.4\%$ for \method-uniform, demonstrating stronger scaling stability when linear and dense attention layers are interleaved.

\noindent\textbf{Short-context behavior.}
Across the three architectures, \method slightly trails \method-uniform at 64K in six of the nine configurations, with throughput $3.9\%$--$10.9\%$ lower than that of \method-uniform. At short contexts, causal imbalance is minor, whereas shortening trailing chunks leaves fewer tokens per rank under tensor parallelism and lowers GPU kernel efficiency. This effect also explains why \method achieves higher throughput at 128K than at 64K on Kimi-K3 15B and 30B in Table~\ref{tab:MainResults}, exceeding $100\%$ retention in Figure~\ref{fig:speedup3}(b). From 256K onward, chunks remain large enough to sustain kernel utilization while causal imbalance dominates, so \method leads consistently across every runnable configuration.

\begin{table*}[!t]
\centering
\caption{\textbf{Ablation study of \method.} Best throughput and peak memory at each context length and on average within each model setting are shown in \textbf{bold}.}
\vspace{0.2em}
\label{tab:ablation}
\setlength{\tabcolsep}{3.6pt}
\renewcommand{\arraystretch}{1.08}
\footnotesize
\begin{tabular}{ccccccccccccccc}
% \begin{tabular}{@{\extracolsep{\fill}}c|ccc|c|*{10}{r}@{}}
\toprule
\multirow{2}{*}[-1.8pt]{\textbf{\#}} & 
\multicolumn{3}{c}{\textbf{Cost Heterogeneity Modeling}} & 
\textbf{Objective} & 
\multicolumn{5}{c}{\textbf{Throughput $\uparrow$ (tokens/s/GPU)}} &
\multicolumn{5}{c}{\textbf{Peak Memory $\downarrow$ (GB)}} \\
\cmidrule(l{2pt}r{2pt}){2-4} \cmidrule(l{2pt}r{2pt}){5-5} \cmidrule(l{2pt}r{2pt}){6-10} \cmidrule(l{2pt}r{2pt}){11-15}
  & Inter-pass & Inter-stage & Inter-Att. & Slot-Dur. & 64K & 128K & 256K & 512K & \textbf{Avg.} & 64K & 128K & 256K & 512K & \textbf{Avg.} \\
\midrule
\multicolumn{15}{l}{\cellcolor{mygray}\textit{DeepSeek-V3.2-15B}} \\
1 & $\times$ & $\times$ & $\times$ & $\times$ & 621.7 & 573.0 & 428.5 & 291.1 & 478.6 & 13.4 & 19.1 & 36.1 & 65.0 & 33.4 \\
2 & $\times$ & $\times$ & \checkmark & $\times$ & 641.5 & 591.1 & 449.6 & 324.6 & 501.7 & \textbf{12.7} & 15.9 & 30.2 & 49.4 & 27.1 \\
3 & \checkmark & $\times$ & $\times$ & $\times$ & 585.3 & 534.7 & 411.8 & 292.9 & 456.2 & 13.3 & 18.9 & 35.3 & 63.5 & 32.8 \\
4 & \checkmark & $\times$ & $\times$ & \checkmark & 641.8 & 569.0 & 432.3 & 315.6 & 489.7 & 13.3 & 18.9 & 34.3 & 60.8 & 31.8 \\
5 & \checkmark & $\times$ & \checkmark & \checkmark & 660.7 & 590.4 & 458.8 & 317.3 & 506.8 & \textbf{12.7} & \textbf{15.8} & \textbf{30.0} & 49.1 & \textbf{26.9} \\
6 & \checkmark & \checkmark & \checkmark & \checkmark & \textbf{703.8} & \textbf{614.6} & \textbf{472.7} & \textbf{335.4} & \textbf{531.6} & \textbf{12.7} & \textbf{15.8} & \textbf{30.0} & \textbf{49.0} & \textbf{26.9} \\
\midrule
\multicolumn{5}{c}{\textit{Gain of \#6 over \#1 (\%)}}
  & +13.2 & +7.3 & +10.3 & +15.2 & +11.1
  & -5.2 & -17.3 & -16.9 & -24.6 & -19.5 \\
\midrule
\multicolumn{15}{l}{\cellcolor{mygray}\textit{+ Indexer Sharing}} \\
7 & \checkmark & $\times$ & \checkmark & \checkmark & 404.0 & 418.2 & 340.2 & 238.2 & 350.2 & \textbf{14.2} & \textbf{17.7} & \textbf{32.6} & 52.0 & \textbf{29.1} \\
8 & \checkmark & \checkmark & \checkmark & \checkmark & \textbf{405.9} & \textbf{425.2} & \textbf{347.7} & \textbf{262.8} & \textbf{360.4} & \textbf{14.2} & \textbf{17.7} & 33.0 & \textbf{51.9} & 29.2 \\
\midrule
\multicolumn{5}{c}{\textit{Gain of \#8 over \#7 (\%)}}
  & +0.5 & +1.7 & +2.2 & +10.3 & +2.9
  & 0.0 & 0.0 & +1.2 & -0.2 & +0.3 \\
\bottomrule
\end{tabular}\vspace{-2mm}
\end{table*}

\subsection{Ablation Study}
\label{sec:ablation}
We conduct an ablation study in Table~\ref{tab:ablation} to isolate the effect of modeling each dimension of cost heterogeneity and optimizing the slot-duration objective. Variants~\#1--\#6 evaluate DeepSeek-V3.2-15B, where every layer carries an identical independent indexer, so all pipeline stages share the same attention configuration while still differing in non-attention components. Baseline~\#1 scales a single forward-derived, stage-averaged cost function by a fixed backward-to-forward ratio, assigns sparse core attention to $\phi_2$, and balances per-chunk total cost. Variant~\#3 instead models forward and backward coefficients separately before summing them for per-chunk total-cost balancing, while~\#2, \#4, and~\#5 selectively enable $\phi_3$ and the SDPS slot-duration objective as summarized in Table~\ref{tab:ablation}. Adding stage-specific modeling in~\#6 recovers full \method in Table~\ref{tab:MainResults}, raising average throughput by $11.1\%$ and lowering average peak memory by $19.5\%$ over~\#1. Variants~\#7--\#8 further introduce strong attention-level inter-stage heterogeneity via cross-layer indexer sharing, comparing stage-averaged coefficients~(\#7) against full \method~(\#8).

\noindent\textbf{Inter-pass modeling and slot-duration objective.}
Comparing~\#1, \#3, and~\#4 confirms that improving cost estimation alone is insufficient. When forward and backward passes scale differently, equalizing per-chunk total cost optimizes a misaligned surrogate objective rather than the 1F1B slot-duration bound. Consequently, although separate pass modeling in~\#3 alters the summed total-cost coefficients and shifts chunk boundaries, the resulting partition can still inflate the 1F1B slot duration, dropping average throughput from $478.6$ to $456.2$\,tokens/s/GPU with losses across 64K--256K and virtually no gain at 512K. Replacing per-chunk balancing with the slot-duration objective in~\#4 resolves this mismatch, raising 512K throughput by $8.4\%$ over~\#1 and lifting average throughput to $489.7$\,tokens/s/GPU. Even when sparse core attention is already modeled in~\#2, adding inter-pass modeling and slot-duration optimization in~\#5 further improves average throughput from $501.7$ to $506.8$\,tokens/s/GPU.

\noindent\textbf{Inter-attention modeling.}
Introducing the truncated basis term $\phi_3$ yields substantial throughput and memory gains. Under per-chunk balancing, \#2 improves 512K throughput by $11.5\%$ and cuts peak memory by $24.0\%$ over~\#1. On top of inter-pass modeling and slot-duration optimization, \#5 raises average throughput by $3.5\%$ over~\#4 from $489.7$ to $506.8$\,tokens/s/GPU, lowers average peak memory from $31.8$ to $26.9$\,GB, and cuts 512K memory by $24.5\%$ over~\#1. This gain arises because~\#1 and~\#4 misclassify sparse core attention as quadratic and severely overestimate late-chunk costs.

\noindent\textbf{Inter-stage modeling.}
Under uniform attention layers, stage-specific modeling in~\#6 raises throughput over~\#5 across all four context lengths by $6.5\%$, $4.1\%$, $3.0\%$, and $5.7\%$ from 64K to 512K, lifting average throughput by $4.9\%$ from $506.8$ to $531.6$\,tokens/s/GPU at virtually identical peak memory of $26.9$\,GB. These gains capture non-attention stage differences in $\omega^q_p$ and $c^q_{p,1}$ across the embedding layer, dense FFNs, MoE layers, and the prediction head. Under cross-layer indexer sharing, as detailed in Appendix~\ref{sec:appendix_implementation}, keeping shared indices local to each virtual stage forces unequal layer counts across virtual stages, resulting in distinct stage depths and active-indexer shares that lead to inter-stage heterogeneity. Modeling stage-specific coefficients in HGCM and pass-budget fractions in SDPS enables~\#8 to outperform~\#7 across all lengths, raising average throughput by $2.9\%$ from $350.2$ to $360.4$\,tokens/s/GPU at virtually identical peak memory of $29.2$ versus $29.1$\,GB. Unlike standard DeepSeek-V3.2, where relative gains stay in the $3.0\%$--$6.5\%$ range, gains under indexer sharing grow sharply from $0.5\%$ at 64K to $10.3\%$ at 512K, which likely reflects stronger chunk skew and stage-wise pass-ratio mismatches, confirming the effectiveness of inter-stage modeling.
\subsection{Further Analyses}
\label{sec:MoreAnalyses}

\begin{figure*}[t]
  \centering
  \includegraphics[width=0.99\linewidth]{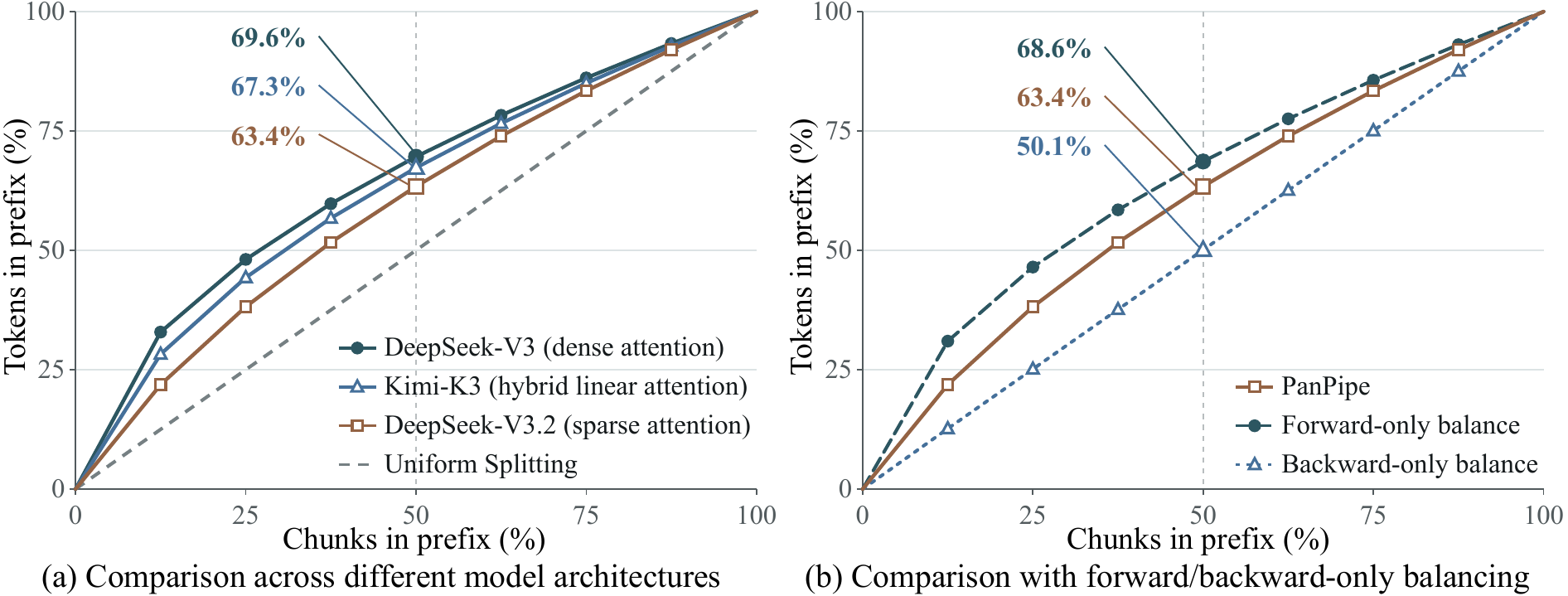}\vspace{-4mm}
  \caption{\textbf{Analysis of the partition boundaries for 15B models at a 512K context length.} For each partition, we plot the fraction of prefix tokens against the fraction of prefix chunks. A curve bowing further above the diagonal indicates a more skewed partition. (a) The skew of \method partitions decreases from dense DeepSeek-V3 through hybrid Kimi-K3 to sparse DeepSeek-V3.2. (b) On DeepSeek-V3.2, \method lies between forward- and backward-only FLOPs-balanced references without recomputation.}\vspace{-2mm}
  \label{fig:analyze_partition}
\end{figure*}
\noindent\textbf{Analysis of partition boundaries.}
To understand how cost heterogeneity reshapes the partition, Figure~\ref{fig:analyze_partition} plots the fraction of prefix tokens against the fraction of prefix chunks for 15B models at a 512K context length. Under HGCM, a chunk's cost grows with position primarily through the basis term $\phi_2$, so the more $\phi_2$ dominates a model's cost, the more aggressively the solver shortens later chunks. In Figure~\ref{fig:analyze_partition}(a), the first four chunks cover $69.6\%$, $67.3\%$, and $63.4\%$ of the sequence on DeepSeek-V3, Kimi-K3, and DeepSeek-V3.2, respectively, with first-to-last chunk ratios of $4.92\times$, $3.91\times$, and $2.73\times$. This ordering is consistent with where each architecture incurs $\phi_2$, namely in every layer of DeepSeek-V3, in one of every four layers of Kimi-K3, and only in the lightning indexer of DeepSeek-V3.2. Figure~\ref{fig:analyze_partition}(b) dissects the DSA partition along the pass dimension. Equalizing forward FLOPs across chunks assigns $68.6\%$ of the tokens to the first four chunks, similar to dense DeepSeek-V3. Equalizing backward FLOPs without recomputation assigns $50.1\%$ to the same four chunks, close to uniform splitting, since backward operators grow almost linearly with chunk length after top-$K$ truncation. Accounting for both passes under recomputation, \method assigns $63.4\%$, lying between the two references and reflecting its slot-duration objective that balances the peak cost of each pass. The exact partitions of all runnable main-experiment configurations are listed in Table~\ref{tab:chunk_sizes} of Appendix~\ref{sec:appendix_implementation}.

\begin{figure*}[t]
  \centering
  \includegraphics[width=0.99\linewidth]{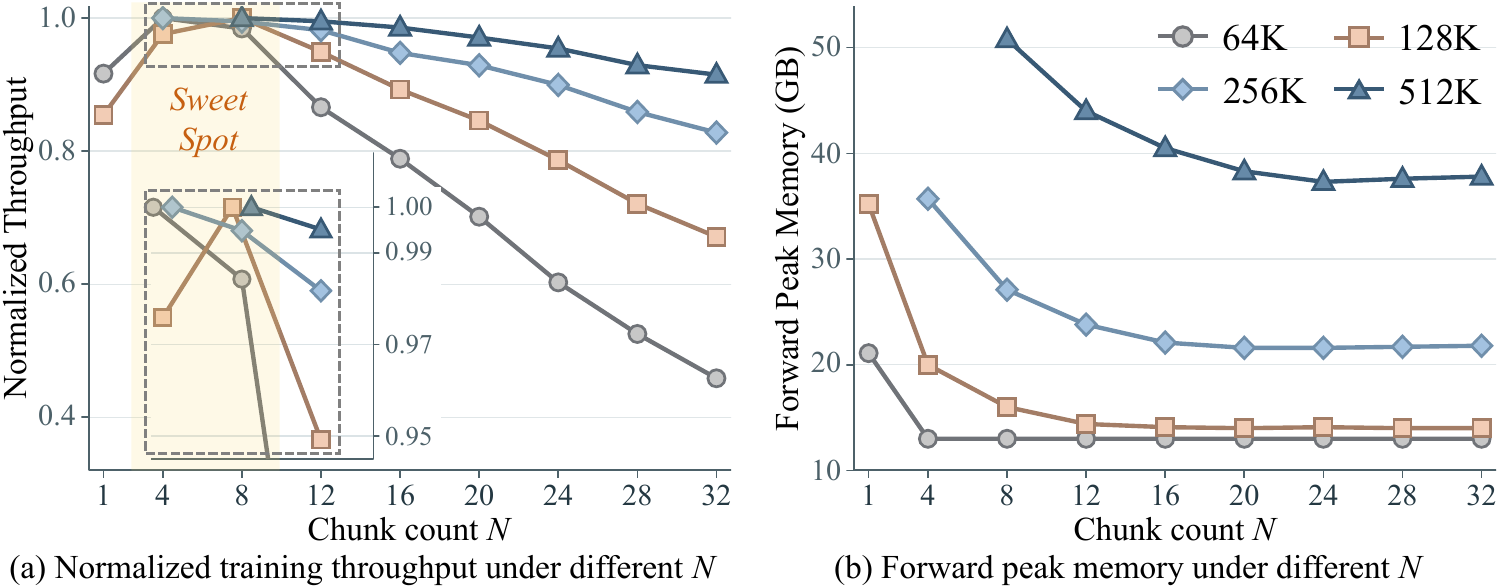}\vspace{-4mm}
  \caption{\textbf{Effect of chunk count $N$ on DeepSeek-V3-3B.} Across 64K--512K, (a) throughput peaks at $N{\in}\{4, 8\}$ and declines as $N$ grows, while (b) forward peak memory drops sharply before plateauing.}\vspace{-3mm}
  \label{fig:analysze_chunknum}
\end{figure*}

\noindent\textbf{Effect of chunk count $N$.}
We evaluate partitions returned by SDPS under different $N$ on DeepSeek-V3-3B with $P{=}4$ to examine how chunk count affects training efficiency and to guide candidate search in Eq.~\ref{eq:Select_N}. As depicted in Figure~\ref{fig:analysze_chunknum}(a), peak throughput consistently emerges in the sweet spot $N{\in}\{4, 8\}$ across 64K to 512K and declines steadily as $N$ grows further. Although total FLOPs per sequence are invariant to $N$, larger $N$ accumulates fixed per-chunk overheads $\omega^q_p$ across more chunks and yields shorter chunks that underutilize GPU kernels. Consequently, throughput drops by $54.1\%$ from $N{=}4$ to $32$ at 64K, versus only $8.5\%$ from $N{=}8$ to $32$ at 512K where chunks remain sufficiently long. 
% Figure~\ref{fig:analysze_chunknum}(b) further shows that forward peak memory drops sharply as $N$ increases up to $16$ and plateaus thereafter, confirming that excessive chunking trades substantial throughput for negligible memory savings. 
Figure~\ref{fig:analysze_chunknum}(b) further shows that forward peak memory drops sharply up to $N{=}16$ and then flattens out, with 512K saving only $3.2$\,GB, \ie, $7.9\%$, from $N{=}16$ to $24$ before leveling off, confirming that excessive chunking trades substantial throughput for diminishing memory savings.
Peak throughput among the tested chunk counts consistently occurs at $N{\in}\{4, 8\}$, motivating small, memory-feasible multiples of $P$ as priority candidates in Eq.~\ref{eq:Select_N}.

\begin{figure*}[t]
  \centering
  \includegraphics[width=0.99\linewidth]{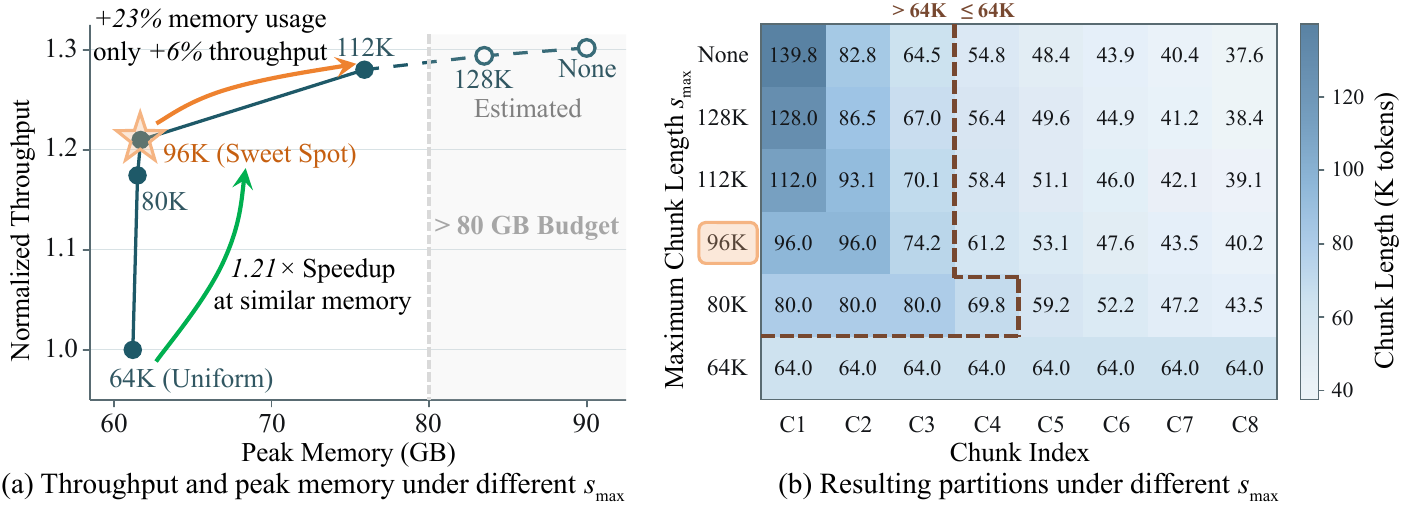}\vspace{-4mm}
  \caption{\textbf{Throughput-memory trade-off under different maximum chunk lengths $s_{\max}$ on Kimi-K3-3B.} At 512K with $N{=}8$, (a) $s_{\max}{=}96$K achieves a $1.21\times$ speedup with nearly unchanged peak memory, whereas larger $s_{\max}$ incurs steep memory growth for diminishing throughput gains, and (b) capping leading chunks shifts tokens into middle chunks while preserving the decreasing tail.}\vspace{-3mm}
  \label{fig:analysze_max_chunk_length}
\end{figure*}

\begin{wrapfigure}{r}{0.41\textwidth}
  \centering
  \includegraphics[width=0.97\linewidth]{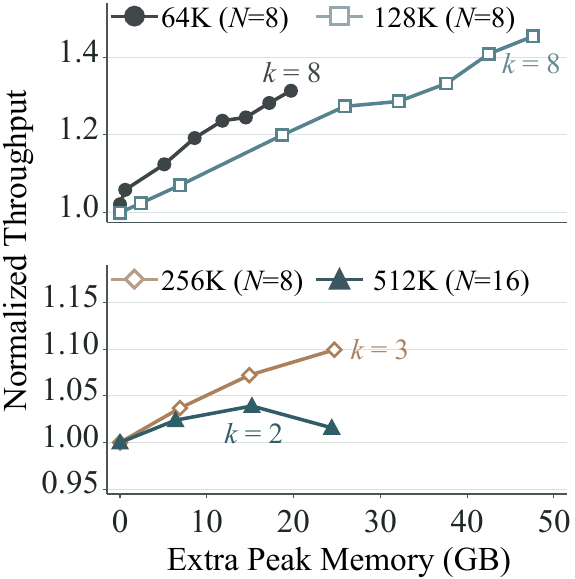}\vspace{-4mm}
  \caption{\textbf{Further speedup via selective recomputation on DeepSeek-V3.2-15B.} Under finer chunking, retaining activations for the last $k$ chunks yields up to $1.45\times$ speedup over full recomputation at the same $N$ and partition. }\vspace{-2mm}
  % \caption{\textbf{Further speedup via selective recomputation on DeepSeek-V3.2-15B.} Reinvesting saved memory to retain activations for the last $k$ chunks yields up to $1.45\times$ speedup over full recomputation.}\vspace{-2mm}
  \label{fig:analyze_recomputation}
\end{wrapfigure}
\noindent\textbf{Throughput-memory trade-off via $s_{\mathrm{max}}$.}
Lengthening leading chunks balances causal loads at the expense of higher activation memory, so \method exposes the maximum chunk length $s_{\max}$ as a knob to trade off throughput and peak memory under a given hardware budget. Figure~\ref{fig:analysze_max_chunk_length}(a) sweeps $s_{\max}$ on Kimi-K3-3B at 512K with $N{=}8$. Raising $s_{\max}$ from 64K, which corresponds to uniform splitting, to 96K yields a $1.21\times$ speedup with nearly identical peak memory, forming a clear sweet spot where most causal imbalance is removed before early-chunk activations dominate memory. As shown in Figure~\ref{fig:analysze_max_chunk_length}(b), capping the leading chunks redistributes excess tokens smoothly into middle chunks while preserving the decreasing tail. Relaxing $s_{\max}$ to 112K pushes throughput to $1.28\times$, only a $6\%$ throughput gain over 96K, while increasing peak memory by $23\%$ as marginal load-balancing gains saturate. Relaxing $s_{\max}$ further to 128K or removing the cap exceeds the 80\,GB device budget for negligible speedup.

\noindent\textbf{Further speedup via selective recomputation.}
To further speed up training, we reinvest the memory headroom saved by \method to retain activations for the last $k$ chunks of each sequence, whose shorter lengths and brief lifetimes under 1F1B minimize extra memory overhead. On DeepSeek-V3.2-15B, we evaluate selective recomputation with $N{=}8$ at 64K--256K and $N{=}16$ at 512K for finer retention granularity, normalizing each curve to full recomputation at the same $N$ and partition. As shown in Figure~\ref{fig:analyze_recomputation}, retaining all eight chunks at 64K and 128K fits comfortably within the device memory budget and yields $1.31\times$ and $1.45\times$ speedups, respectively. At both 256K and 512K, up to three retained chunks fit within the remaining memory headroom, achieving peak speedups of $1.10\times$ at $k{=}3$ and $1.04\times$ at $k{=}2$, respectively. As context length grows, a smaller share of each sequence can skip recomputation within the device memory budget, so the resulting gains narrow.

\section{Conclusion}
\label{sec:conclusion}
We present \method, a generalized sequence pipeline parallelism framework across attention mechanisms for long-context training. Despite diverse architectural designs, the cost heterogeneity across attention operators, passes, and pipeline stages can be captured by a unified formulation with pass- and stage-specific coefficients. \method combines a heterogeneity-aware generalized cost model, a budget-decoupled bi-level partition solver that directly minimizes the 1F1B slot-duration bound, and an attention-mechanism-agnostic chunk scheduler built on unified prefix-state dependencies. Across dense, sparse, and hybrid linear attention models up to 1M tokens, \method achieves up to $1.45\times$ speedup and up to $2.15\times$ peak memory reduction over Megatron, enables training in 18 configurations where Megatron runs out of memory, and outperforms its uniform variant across all runnable 256K--1M settings by up to $1.30\times$ speedup. For future work, we plan to extend \method to variable-length sequence packing and jointly optimize chunk boundaries, selective recomputation, and inter-stage communication overlap.

% =====================================================================
\bibliographystyle{plainnat}
\bibliography{references}

\clearpage
\section{Appendix}
\label{sec:appendix}
\setcounter{table}{0}
\renewcommand{\thetable}{A\arabic{table}}
\renewcommand{\theHtable}{A\arabic{table}}

\setcounter{equation}{0}
\renewcommand{\theequation}{A\arabic{equation}}
\renewcommand{\theHequation}{A\arabic{equation}}

\setcounter{figure}{0}
\renewcommand{\thefigure}{A\arabic{figure}}
\renewcommand{\theHfigure}{A\arabic{figure}}

\renewcommand{\thealgorithm}{A\arabic{algorithm}}
\renewcommand{\theappthm}{A\arabic{appthm}}

% ==============================================================================
In this appendix, we provide details of our experimental implementation, theoretical proofs related to our approach, and the algorithms of our slot-duration-oriented partition solver. 
% ==============================================================================

% ==============================================================================

\subsection{Implementation Details}
\label{sec:appendix_implementation}

\noindent\textbf{Hardware and Software Environment.}
Table~\ref{tab:env} summarizes the compute node specifications and software stack used across all experiments.

\vspace{-2mm}
\begin{table}[h]
\centering
\caption{Hardware and software specifications of the experimental cluster.}
\label{tab:env}
\small
\begin{tabular}{lll}
\toprule
\textbf{Category} & \textbf{Component} & \textbf{Specification} \\
\midrule
\multirow{3}{*}{Hardware}
  & CPU & $2 \times$ Intel Xeon Platinum 8350C (2.60\,GHz, 32C/64T per CPU) \\
  & Host Memory & 1.5\,TiB DRAM per node \\
  & GPU & $8 \times$ NVIDIA A800-SXM4-80GB per node \\
\midrule
Interconnect & Intra- / Inter-node & NVLink / InfiniBand \\
\midrule
\multirow{2}{*}{System}
  & OS / Kernel & Ubuntu 24.04.2 LTS / Linux 5.15.0-124 \\
  & NVIDIA Driver & 535.230.02 \\
\midrule
\multirow{4}{*}{Software}
  & CUDA Toolkit & 12.9 (V12.9.86) \\
  & PyTorch & 2.8.0 (NVIDIA NGC 25.06) \\
  & cuDNN / NCCL & 9.16.0 / 2.27.3 \\
  & Transformers / Triton & 5.3.0 / 3.3.0 \\
\bottomrule
\end{tabular}
\end{table}

\noindent\textbf{Model Architectures.}
All three model families (Kimi-K3, DeepSeek-V3, and DeepSeek-V3.2) are constructed as 16-layer Mixture-of-Experts (MoE) architectures across three approximate parameter scales (3B, 15B, and 30B). In every model, layer~1 uses a dense feed-forward network (FFN), while layers~2--16 employ MoE layers routing each token to the top-8 experts. Table~\ref{tab:models} lists the detailed architectural parameters, where the expert count reflects routed experts only and Q/KV Rank denotes the low-rank projection dimensions for queries and keys/values. 
As for attention-specific details, Kimi-K3 uses NoPE MLA on layers~4, 8, 12, and 16 and KDA on the remaining 12 layers, with MoE latent dimensions of 1280, 1024, and 1448 for the 3B, 15B, and 30B scales, respectively. DeepSeek-V3 employs dense causal MLA in all 16 layers. DeepSeek-V3.2 equips each layer with an independent lightning indexer containing 64 heads of dimension 128, selecting up to $K = 2048$ key positions per query.

\vspace{-2mm}
\begin{table}[h]
\centering
\caption{Architectural configurations of the evaluated 16-layer MoE models. Size denotes the approximate total parameter count; Dense FFN and Expert FFN report intermediate hidden dimensions.}
\label{tab:models}
\small
\begin{tabular}{lrrrrrrr}
\toprule
\textbf{Model} & \textbf{Size} & \textbf{Hidden} & \textbf{Heads} & \textbf{Dense FFN} & \textbf{Expert FFN} & \textbf{Experts} & \textbf{Q / KV Rank} \\
\midrule
\multirow{3}{*}{DeepSeek-V3}
  & 3B  & 2560 & 40 & 5120  & 2048 & 8   & 512 / 256 \\
  & 15B & 2048 & 32 & 5248  & 608  & 256 & 448 / 144 \\
  & 30B & 2880 & 48 & 7424  & 864  & 256 & 640 / 208 \\
\midrule
\multirow{3}{*}{DeepSeek-V3.2}
  & 3B  & 2560 & 40 & 5120  & 2048 & 8   & 512 / 512 \\
  & 15B & 2048 & 32 & 5248  & 608  & 256 & 448 / 512 \\
  & 30B & 3072 & 48 & 7936  & 832  & 256 & 672 / 512 \\
\midrule
\multirow{3}{*}{Kimi-K3}
  & 3B  & 2560 & 36 & 12288 & 1024 & 8   & 576 / 192 \\
  & 15B & 2048 & 32 & 9728  & 896  & 336 & 432 / 144 \\
  & 30B & 2896 & 40 & 13648 & 1248 & 336 & 624 / 208 \\
\bottomrule
\end{tabular}
\end{table}

\noindent\textbf{Training Hyperparameters.}
Table~\ref{tab:hyperparams} summarizes the training configuration of each model family. All runs use a micro-batch size of one (\ie, one full sequence per micro-batch), BF16 precision, cosine learning-rate decay, a weight decay of 0.1, and gradient-norm clipping at 1.0. All runs enable sequence parallelism with an expert tensor parallelism degree of one and all-to-all token dispatching for MoE. The pipeline degree is fixed at four, \ie, $P=4$ physical pipeline ranks, for every configuration. When VPP is set to two, the model layers are split into eight virtual stages assigned round-robin across the four ranks with two non-contiguous ones per rank. HGCM models each virtual stage individually, while SDPS groups co-located virtual stages by rank as described in Section~\ref{sec:solver}.

\newcolumntype{Y}{>{\centering\arraybackslash}X}
\begin{table}[t]
\centering
\caption{Training configuration in our experiments. The data, precision, and optimization settings are shared within each model family, while the parallelism configurations are listed in 3B/15B/30B order.}
\label{tab:hyperparams}
\setlength{\tabcolsep}{10pt}
\renewcommand{\arraystretch}{1.08}
\small
\begin{tabularx}{\columnwidth}{lYYY}
\toprule
\textbf{Hyperparameter} & \textbf{DeepSeek-V3} & \textbf{DeepSeek-V3.2} & \textbf{Kimi-K3} \\
\midrule
\multicolumn{4}{l}{\cellcolor{mygray}\textit{Data and Precision}} \\
Training input & Pile-test & Synthetic tokens & Pile-test \\
Micro-batch size & 1 & 1 & 1 \\
Training precision & BF16 & BF16 & BF16 \\
\midrule
\multicolumn{4}{l}{\cellcolor{mygray}\textit{Optimization}} \\
Optimizer & Adam & Distributed Adam & Adam \\
Adam $\beta_1$ & 0.9  & 0.9  & 0.9 \\
Adam $\beta_2$ & 0.999 & 0.999 & 0.999 \\
% Adam $\epsilon$ & $1e^{-8}$ & $1e^{-8}$ & $1e^{-8}$ \\
Moment precision & FP32 & BF16 & FP32 \\
Weight decay & 0.1 & 0.1 & 0.1 \\
Grad clip & 1.0 & 1.0 & 1.0 \\
Peak learning rate & $10^{-6}$ & $10^{-5}$ & $10^{-6}$ \\
Min learning rate  & $10^{-7}$ & $0$       & $10^{-7}$ \\
LR schedule & Cosine, 5000 steps & Cosine, 5000 steps & Cosine, 5000 steps \\
LR warmup & 10 steps & 10 steps & 10 steps \\
\midrule
\multicolumn{4}{l}{\cellcolor{mygray}\textit{Parallelism} (Listed in 3B / 15B / 30B order)} \\
\# GPUs & 8 / 16 / 32 & 8 / 16 / 32 & 8 / 16 / 32 \\
DP & 1 / 1 / 1 & 1 / 1 / 1  & 1 / 1 / 1  \\
TP & 2 / 4 / 8 & 2 / 4 / 8 & 2 / 4 / 8 \\
EP & 1 / 4 / 8 & 2 / 4 / 8 & 1 / 4 / 8 \\
PP & 4 / 4 / 4 & 4 / 4 / 4 & 4 / 4 / 4 \\
VPP & 2 / 2 / 2 & 2 / 2 / 2 & 1 / 1 / 1 \\
\bottomrule
\end{tabularx}
\end{table}

\noindent\textbf{Cross-Layer Indexer Sharing Setup.}
To evaluate strong inter-stage heterogeneity in Section~\ref{sec:ablation}, we construct a 24-layer DeepSeek-V3.2 variant. Following the DeepSeek-V3.2-15B settings in Tables~\ref{tab:models}--\ref{tab:hyperparams}, this variant differs only in layer count, dense-layer allocation, expert width, and indexer sharing. Specifically, layers~1--3 use dense FFNs, and layers~4--24 use MoE layers with an intermediate dimension of $416$ for both routed and shared experts. For cross-layer indexer sharing, the lightning indexer is executed only at layers~1, 2, 3, 7, 11, 15, 19, and~23, while each remaining layer reuses the top-$K$ indices produced by the nearest preceding index-computing layer. Under $\mathrm{PP}=4$ and $\mathrm{VPP}=2$, each virtual stage must start with an index-computing layer so that shared indices remain local to the stage. Consequently, the $24$ layers are partitioned across the $8$ virtual stages as $(1, 1, 4, 4, 4, 4, 4, 2)$ layers, each carrying one active indexer, creating inter-stage heterogeneity in both depth and active-indexer share. 

\begin{table*}[p]
\centering
\caption{Exact per-chunk token lengths used in the main experiments. \method chunk lengths are listed in sequence order. The last column reports the explicit maximum chunk-length constraint $s_{\max}$ when enabled, and leading chunks that attain the cap are shaded in lavender \textcolor{brandIndigo!30}{\rule{1.5em}{0.8em}}.}
\label{tab:chunk_sizes}
\footnotesize
\setlength{\tabcolsep}{4pt}
\renewcommand{\arraystretch}{1.08}
\begin{tabularx}{\textwidth}{crrrXc}
\toprule
\textbf{Model} & \textbf{Size} & $L$ & $N$ & \textbf{\method Chunk Lengths (in order from chunk~$0$ to chunk~$N{-}1$)} & $s_{\max}$ \\
\midrule
\multirow{14}{*}{\rotatebox[origin=c]{90}{DeepSeek-V3}}
  & 3B  & 64K  & 4 & 24448, 16512, 13184, 11392 & -- \\
  & 3B  & 128K & 8 & 33152, 21248, 17024, 14464, 12800, 11648, 10752, 9984 & -- \\
  & 3B  & 256K & 8 & 76672, 41600, 32256, 27264, 24064, 21760, 19968, 18560 & -- \\
  & 3B  & 512K & 8 & 167040, 80640, 62080, 52480, 46208, 41728, 38400, 35712 & -- \\
  \cline{2-6}
  & 15B & 64K  & 4 & 26240, 16000, 12544, 10752 & -- \\
  & 15B & 128K & 4 & 57472, 30336, 23424, 19840 & -- \\
  & 15B & 256K & 4 & 122496, 57728, 44416, 37504 & -- \\
  & 15B & 512K & 8 & 172416, 79744, 61184, 51584, 45440, 41088, 37760, 35072 & -- \\
  & 15B & 1M   & 8 & 357504, 156672, 120192, 101248, 89216, 80640, 74112, 68992 & -- \\
  \cline{2-6}
  & 30B & 64K  & 4 & 26112, 16000, 12672, 10752 & -- \\
  & 30B & 128K & 4 & 57600, 30208, 23424, 19840 & -- \\
  & 30B & 256K & 4 & 121984, 57984, 44544, 37632 & -- \\
  & 30B & 512K & 8 & 172032, 79872, 61312, 51584, 45440, 41088, 37760, 35200 & -- \\
  & 30B & 1M   & 8 & 356608, 156800, 120320, 101376, 89344, 80768, 74240, 69120 & -- \\
\midrule
\multirow{18}{*}{\rotatebox[origin=c]{90}{DeepSeek-V3.2}}
  & 3B  & 64K  & 4  & 18432, 17152, 15872, 14080 & -- \\
  & 3B  & 128K & 4  & 39680, 34304, 30720, 26368 & -- \\
  & 3B  & 256K & 4  & 87040, 68352, 58112, 48640 & -- \\
  & 3B  & 512K & 16 & 63232, 51968, 45056, 40192, 36608, 34048, 31744, 29952, 28416, 26880, 25344, 24064, 23040, 22016, 21248, 20480 & -- \\
  \cline{2-6}
  & 15B & 64K  & 4  & 18944, 16896, 15872, 13824 & -- \\
  & 15B & 128K & 4  & 40448, 34304, 30208, 26112 & -- \\
  & 15B & 256K & 4  & 88576, 68096, 57344, 48128 & -- \\
  & 15B & 512K & 8  & 114688, 85504, 70656, 61440, 55296, 49664, 45056, 41984 & -- \\
  & 15B & 1M   & 32 & \colorbox{brandIndigo!15}{40960$\times 11$}, 40448, 38400, 36352, 34816, 33280, 31744, 30720, 29696, 28672, 28160, 27136, 26624, 25600, 25088, 24576, 24064, 23552, 23040, 22528, 22016, 21504 & 40K \\
  \cline{2-6}
  & 30B & 64K  & 4  & 18432, 17408, 15360, 14336 & -- \\
  & 30B & 128K & 4  & 39936, 33792, 30720, 26624 & -- \\
  & 30B & 256K & 4  & 86016, 68608, 58368, 49152 & -- \\
  & 30B & 512K & 4  & 187392, 135168, 109568, 92160 & -- \\
  & 30B & 1M   & 16 & 150528, 111616, 92160, 79872, 71680, 65536, 60416, 56320, 53248, 50176, 48128, 45056, 43008, 41984, 39936, 38912 & -- \\
\midrule
\multirow{14}{*}{\rotatebox[origin=c]{90}{Kimi-K3}}
  & 3B  & 64K  & 4 & 20352, 17024, 14848, 13312 & -- \\
  & 3B  & 128K & 4 & 45824, 33536, 27648, 24064 & -- \\
  & 3B  & 256K & 4 & 104064, 64128, 50688, 43264 & -- \\
  & 3B  & 512K & 8 & \colorbox{brandIndigo!15}{114688}, 95360, 71808, 59776, 52352, 47104, 43136, 40064 & 112K \\
  \cline{2-6}
  & 15B & 64K  & 4 & 20864, 17024, 14592, 13056 & -- \\
  & 15B & 128K & 4 & 46720, 33536, 27264, 23552 & -- \\
  & 15B & 256K & 4 & 106496, 63488, 49792, 42368 & -- \\
  & 15B & 512K & 8 & 148096, 84096, 65280, 55296, 48768, 44160, 40704, 37888 & -- \\
  & 15B & 1M   & 8 & \colorbox{brandIndigo!15}{163840, 163840, 163840}, 147200, 121728, 105984, 95104, 87040 & 160K \\
  \cline{2-6}
  & 30B & 64K  & 4 & 20096, 17024, 14976, 13440 & -- \\
  & 30B & 128K & 4 & 44800, 33792, 28032, 24448 & -- \\
  & 30B & 256K & 4 & 102656, 64512, 51200, 43776 & -- \\
  & 30B & 512K & 8 & 140416, 84992, 66560, 56448, 49920, 45312, 41728, 38912 & -- \\
  & 30B & 1M   & 8 & \colorbox{brandIndigo!15}{262144}, 186752, 137856, 114304, 99712, 89600, 82048, 76160 & 256K \\
\bottomrule
\end{tabularx}
\end{table*}

\noindent\textbf{Exact Chunk Partitions.}
\label{sec:exact_partition} 
In each configuration, \method-uniform and \method use the same chunk count $N$ and differ only in the chunk boundaries. Table~\ref{tab:chunk_sizes} lists the selected $N$ and exact per-chunk token lengths across all runnable configurations. For the four memory-tight settings, the unconstrained partition of \method would exceed GPU memory, so we enable the maximum chunk-length constraint $s_{\max}$ while keeping $N$ unchanged. In all four cases the cap binds exactly on the leading chunks, which attain $s_{\max}$ in Table~\ref{tab:chunk_sizes}, \eg, $11$ consecutive chunks at $40960$ for DeepSeek-V3.2 15B/1M, while the trailing chunks retain their decreasing profile.

% ==============================================================================
% \clearpage
\subsection{Theoretical Proofs}
\label{sec:appendix_proofs}
% ==============================================================================

\begin{proposition}[1F1B Sequence Pipeline Makespan Bound]
\label{prop:makespan}
Consider a $P$-stage pipeline executing $M$ sequences per iteration, each partitioned into $N$ chunks according to $\bm{b} \in \mathcal{F}_N$, under the partial-order constraints in Eq.~\ref{eq:Scheduler} and negligible inter-stage communication. Then there exists a valid non-interleaved 1F1B schedule whose iteration makespan $C_{\max}$ satisfies
\[
C_{\max} \le (MN + P + N - 2)\, T_{\mathrm{slot}}(\bm{b}).
\]
\end{proposition}

\begin{proof}
For brevity, write $T_{p,\max}^{\mathrm{fw}} \triangleq \max_i T_{p,i}^{\mathrm{fw}}(\bm{b})$, $T_{p,\max}^{\mathrm{bw}} \triangleq \max_i T_{p,i}^{\mathrm{bw}}(\bm{b})$, and $T_{\mathrm{slot}} \triangleq T_{\mathrm{slot}}(\bm{b})$ (so $T_{p,\max}^{\mathrm{fw}} + T_{p,\max}^{\mathrm{bw}} \le T_{\mathrm{slot}}$ for all $p$). Denote the forward and backward tasks of chunk $i {\in} \{0,\dots,N{-}1\}$ in sequence $m {\in} \{0,\dots,M{-}1\}$ on stage $p \in \{1,\dots,P\}$ by $\mathrm{E}_{p,m,i}^{\mathrm{fw}}$ and $\mathrm{E}_{p,m,i}^{\mathrm{bw}}$, respectively. Define the cumulative peak forward launch delay before the first chunk reaches stage $p$ as $S_p^{\mathrm{fw}} \triangleq \sum_{q=1}^{p-1} T_{q,\max}^{\mathrm{fw}}$ (with $S_1^{\mathrm{fw}} = 0$), and the number of warm-up slots on stage $p$ before its first backward task begins as $d_p \triangleq (N-1) + (P-p) \ge 0$.

\vspace{2mm}\noindent\textbf{Feasibility of the slot duration.} On stage $p$, divide the timeline starting at $S_p^{\mathrm{fw}}$ into local slots of period $T_{\mathrm{slot}}$ indexed by $j \in \mathbb{N}$, and within each slot $j$ reserve disjoint forward and backward windows that are sufficient to complete any corresponding chunk task:
\begin{align*}
\big[S_p^{\mathrm{fw}} {+} j\, T_{\mathrm{slot}},\; S_p^{\mathrm{fw}} {+} j\, T_{\mathrm{slot}} {+} T_{p,\max}^{\mathrm{fw}}\big), \quad \big[S_p^{\mathrm{fw}} {+} j\, T_{\mathrm{slot}} {+} T_{p,\max}^{\mathrm{fw}},\; S_p^{\mathrm{fw}} {+} j\, T_{\mathrm{slot}} {+} T_{p,\max}^{\mathrm{fw}} {+} T_{p,\max}^{\mathrm{bw}}\big).
\end{align*}
We place each forward task $\mathrm{E}_{p,m,i}^{\mathrm{fw}}$ into the forward window of slot $j^{\mathrm{fw}}(m,i) = mN + i$ and each backward task $\mathrm{E}_{p,m,i}^{\mathrm{bw}}$ into the backward window of slot $j^{\mathrm{bw}}(p,m,i) = mN + (N - 1 - i) + d_p$. Since both $j^{\mathrm{fw}}(m,i)\in \{0,\dots,MN{-}1\}$ and $j^{\mathrm{bw}}(p,m,i)\in \{d_p,\dots,d_p{+}MN{-}1\}$ assign distinct non-negative slot indices to different $(m,i)$ pairs and the two windows within each slot are disjoint, no two tasks on stage $p$ overlap.

We now verify all five partial-order constraints in Eq.~\ref{eq:Scheduler} wherever neighboring indices exist, letting $s(\cdot)$ and $e(\cdot)$ denote task start and completion times. Within stage $p$, $j^{\mathrm{fw}}(m,i-1) < j^{\mathrm{fw}}(m,i)$ and $j^{\mathrm{bw}}(p,m,i) < j^{\mathrm{bw}}(p,m,i-1)$ ensure both intra-stage chunk dependencies, \ie, $\mathrm{E}_{p,m,i-1}^{\mathrm{fw}} \prec \mathrm{E}_{p,m,i}^{\mathrm{fw}}$ and $\mathrm{E}_{p,m,i}^{\mathrm{bw}} \prec \mathrm{E}_{p,m,i-1}^{\mathrm{bw}}$. Across stages, using $S_{p+1}^{\mathrm{fw}} = S_p^{\mathrm{fw}} + T_{p,\max}^{\mathrm{fw}}$, $d_p = d_{p+1} + 1$, and $T_{p+1,\max}^{\mathrm{fw}} + T_{p+1,\max}^{\mathrm{bw}} \le T_{\mathrm{slot}}$, both inter-stage dependencies $\mathrm{E}_{p-1,m,i}^{\mathrm{fw}} \prec \mathrm{E}_{p,m,i}^{\mathrm{fw}}$ and $\mathrm{E}_{p+1,m,i}^{\mathrm{bw}} \prec \mathrm{E}_{p,m,i}^{\mathrm{bw}}$ hold:
\begin{align*}
e(\mathrm{E}_{p-1,m,i}^{\mathrm{fw}})
&\le S_{p-1}^{\mathrm{fw}} + T_{p-1,\max}^{\mathrm{fw}} + j^{\mathrm{fw}}(m,i)\, T_{\mathrm{slot}}
 = S_p^{\mathrm{fw}} + j^{\mathrm{fw}}(m,i)\, T_{\mathrm{slot}}
 = s(\mathrm{E}_{p,m,i}^{\mathrm{fw}}), \\
e(\mathrm{E}_{p+1,m,i}^{\mathrm{bw}})
&\le S_p^{\mathrm{fw}} + T_{p,\max}^{\mathrm{fw}} + \big(T_{p+1,\max}^{\mathrm{fw}} + T_{p+1,\max}^{\mathrm{bw}}\big) + j^{\mathrm{bw}}(p+1,m,i)\, T_{\mathrm{slot}} \\
&\le S_p^{\mathrm{fw}} + T_{p,\max}^{\mathrm{fw}} + j^{\mathrm{bw}}(p,m,i)\, T_{\mathrm{slot}}
 = s(\mathrm{E}_{p,m,i}^{\mathrm{bw}}).
\end{align*}
For the forward-before-backward constraint $\mathrm{E}_{p,m,i}^{\mathrm{fw}} \prec \mathrm{E}_{p,m,i}^{\mathrm{bw}}$, subtracting the two slot indices gives
\begin{align*}
j^{\mathrm{bw}}(p,m,i) - j^{\mathrm{fw}}(m,i) = (N - 1 - 2i) + d_p = 2(N - 1 - i) + (P - p) \ge 0,
\end{align*}
so $\mathrm{E}_{p,m,i}^{\mathrm{bw}}$ never precedes $\mathrm{E}_{p,m,i}^{\mathrm{fw}}$, as the backward window follows the forward one within each slot.

\vspace{2mm}\noindent\textbf{Slot count and makespan.} Since the forward tasks occupy slots up to $MN - 1$ and the backward tasks occupy slots up to $d_p + MN - 1$ with $d_p \ge 0$, every task on stage $p$ finishes by the end of local slot $d_p + MN - 1$, \ie, after $MN + d_p$ local slots from $S_p^{\mathrm{fw}}$. Combining this with $S_p^{\mathrm{fw}} \le (p - 1)\, T_{\mathrm{slot}}$, we obtain
\begin{align*}
C_{\max} &\le \max_p \big(S_p^{\mathrm{fw}} + (MN + d_p)\, T_{\mathrm{slot}}\big) \le \max_p \big[(p - 1) + MN + (N - 1) + (P - p)\big]\, T_{\mathrm{slot}} \\
&= (MN + P + N - 2)\, T_{\mathrm{slot}}(\bm{b}).
\end{align*}
\end{proof}

% ==============================================================================

\begin{proposition}[Exactness of Bi-Level Budget Decoupling]
\label{thm:bi_level_equiv}
For any fixed $N \in \mathcal{N}$, the slot-duration minimization problem in Eq.~\ref{eq:Objective} and the bi-level formulation in Eqs.~\ref{eq:Inner}--\ref{eq:Outer} attain the exact same optimal value:
\[
\min_{\bm{b} \in \mathcal{F}_N} T_{\mathrm{slot}}(\bm{b})
= \min_{\bm{r} \in [0, 1]^P} T^{\ast}_N(\bm{r}).
\]
Moreover, for any outer minimizer $\bm{r}_N^{\ast} \in \arg\min_{\bm{r} \in [0,1]^P} T^{\ast}_N(\bm{r})$, the corresponding inner minimizer $\bm{b}_N(\bm{r}_N^{\ast})$ of Eq.~\ref{eq:Inner} is globally optimal for Eq.~\ref{eq:Objective}.
\end{proposition}

\begin{proof}
Adopt the convention $0/0 = 0$ and $x/0 = +\infty$ for $x > 0$. We first note that for any $a, b \ge 0$,
\[
a + b = \min_{r \in [0, 1]} \max\!\left(\frac{a}{r},\, \frac{b}{1 - r}\right).
\]
Indeed, the case $a {=} b {=} 0$ is immediate under $0/0 = 0$. Otherwise, any finite $t = \max(a/r,\, b/(1-r))$ satisfies $a \le rt$ and $b \le (1-r)t$, hence $a + b \le t$, and equality is attained at $r^{\ast} = a/(a+b) \in [0, 1]$.

\vspace{1mm}
Now fix any partition $\bm{b} \in \mathcal{F}_N$, and write $T_{p,\max}^{\mathrm{fw}}(\bm{b}) \triangleq \max_i T_{p,i}^{\mathrm{fw}}(\bm{b}) \ge 0$ and $T_{p,\max}^{\mathrm{bw}}(\bm{b}) \triangleq \max_i T_{p,i}^{\mathrm{bw}}(\bm{b}) \ge 0$. Applying the identity above to each stage $p$ yields
\[
T_{\mathrm{slot}}(\bm{b})
= \max_{p} \big(T_{p,\max}^{\mathrm{fw}}(\bm{b}) + T_{p,\max}^{\mathrm{bw}}(\bm{b})\big)
= \max_{p} \min_{r_p \in [0, 1]} \max\!\left(\frac{T_{p,\max}^{\mathrm{fw}}(\bm{b})}{r_p},\, \frac{T_{p,\max}^{\mathrm{bw}}(\bm{b})}{1 - r_p}\right).
\]
Because each scalar variable $r_p$ appears only in the $p$-th component of the outer $\max_p$, choosing each $r_p$ independently as a per-stage minimizer $r_p^{\ast}(\bm{b}) \in [0, 1]$ from the identity above achieves every stage-wise minimum simultaneously, so $\max_p$ and $\min_{\bm{r} \in [0, 1]^P}$ commute exactly. Since division by $r_p \ge 0$ and $1-r_p \ge 0$ preserves $\max_i$ under our convention, expanding $T_{p,\max}^{\mathrm{fw}}(\bm{b})$ and $T_{p,\max}^{\mathrm{bw}}(\bm{b})$ over chunks $i$, minimizing both sides over $\bm{b} \in \mathcal{F}_N$, and exchanging the two $\min$ operators give
\[
\min_{\bm{b} \in \mathcal{F}_N} T_{\mathrm{slot}}(\bm{b})
= \min_{\bm{r} \in [0, 1]^P} \min_{\bm{b} \in \mathcal{F}_N} \max_{p, i} \max\!\left(\frac{T_{p,i}^{\mathrm{fw}}(\bm{b})}{r_p},\, \frac{T_{p,i}^{\mathrm{bw}}(\bm{b})}{1 - r_p}\right)
= \min_{\bm{r} \in [0, 1]^P} T_N^{\ast}(\bm{r}),
\]
where the last equality holds because, for fixed $\bm{r}$ and $\bm{b}$, the constraints $T_{p,i}^{\mathrm{fw}}(\bm{b}) \le r_p \bar{T}$ and $T_{p,i}^{\mathrm{bw}}(\bm{b}) \le (1-r_p)\bar{T}$ reduce to $\bar{T} \ge \max_{p,i}\max\big(T_{p,i}^{\mathrm{fw}}(\bm{b})/r_p,\, T_{p,i}^{\mathrm{bw}}(\bm{b})/(1-r_p)\big)$, whose minimum over $\bar{T} \ge 0$ is that maximum itself, and further minimizing over $\bm{b} \in \mathcal{F}_N$ yields $T_N^{\ast}(\bm{r})$ by Eq.~\ref{eq:Inner}.

Finally, let $\bm{b}^{\ast} = \bm{b}_N(\bm{r}_N^{\ast})$ be the inner minimizer at an outer minimizer $\bm{r}_N^{\ast}$. By feasibility in Eq.~\ref{eq:Inner}, every stage $p$ satisfies $T_{p,\max}^{\mathrm{fw}}(\bm{b}^{\ast}) \le r_{N,p}^{\ast}\, T_N^{\ast}(\bm{r}_N^{\ast})$ and $T_{p,\max}^{\mathrm{bw}}(\bm{b}^{\ast}) \le (1 - r_{N,p}^{\ast})\, T_N^{\ast}(\bm{r}_N^{\ast})$, so summing the two passes and taking $\max_p$ yield
\begin{align*}
T_{\mathrm{slot}}(\bm{b}^{\ast})
& = \max_{p}\big(T_{p,\max}^{\mathrm{fw}}(\bm{b}^{\ast}) + T_{p,\max}^{\mathrm{bw}}(\bm{b}^{\ast})\big) \\
& \le \max_{p}\big(r_{N,p}^{\ast} + 1 - r_{N,p}^{\ast}\big)\, T_N^{\ast}(\bm{r}_N^{\ast})
= T_N^{\ast}(\bm{r}_N^{\ast})
= \min_{\bm{b} \in \mathcal{F}_N} T_{\mathrm{slot}}(\bm{b}),
\end{align*}
establishing global optimality of $\bm{b}^{\ast}$ for Eq.~\ref{eq:Objective}.
\end{proof}

% ==============================================================================

To reuse the inner solver for both pass-split evaluations ($\bm{\alpha}=\bm{r}$, $\bm{\beta}=\bm{1}-\bm{r}$) and sub-box relaxations ($\bm{\alpha}=\bm{u}$, $\bm{\beta}=\bm{1}-\bm{l}$), we generalize Eq.~\ref{eq:Inner} to arbitrary budget fractions $\bm{\alpha}, \bm{\beta} \in [0, 1]^P$:
\begin{equation}
\label{eq:gen_inner}
h_N(\bm{\alpha}, \bm{\beta}) \triangleq \min_{\bm{b} \in \mathcal{F}_N,\, \bar{T} \ge 0} \bar{T}
\quad \text{s.t.} \quad
T_{p,i}^{\mathrm{fw}}(\bm{b}) \le \alpha_p \bar{T}, \quad
T_{p,i}^{\mathrm{bw}}(\bm{b}) \le \beta_p \bar{T}, \quad \forall p, i,
\end{equation}
with $h_N(\bm{\alpha}, \bm{\beta}) = +\infty$ if infeasible, so that $T^{\ast}_N(\bm{r}) = h_N(\bm{r}, \bm{1} - \bm{r})$. Following Section~\ref{sec:preliminaries}, the feasible partition set $\mathcal{F}_N$ includes the optional cap $s_i \le s_{\max}$ when active (otherwise $s_{\max} = L$), with grid step $a > 0$ and $s_{\min} \in a\mathbb{Z}_{>0}$.

\begin{proposition}[Contiguity and Exactness of Reachable-Interval Propagation]
\label{prop:interval_prop}
Fix $(\bm{\alpha}, \bm{\beta})$ and a trial budget $\bar{T} \ge 0$, and write $T_p^q(x, y) \triangleq \omega_p^q + (\bm{c}_p^q)^\top \bm{\phi}(x, y)$ for any chunk $[x, y) \subseteq [0, L)$, where $\bm{\phi}(x, y)$ evaluates the basis terms in Eq.~\ref{Eq:Basis_Terms} over $[x, y)$. Call $[x, y)$ \emph{admissible} if $x, y \in a\mathbb{N}$, $s_{\min} \le y - x \le s_{\max}$, $T_p^{\mathrm{fw}}(x, y) \le \alpha_p \bar{T}$, and $T_p^{\mathrm{bw}}(x, y) \le \beta_p \bar{T}$ for all $p$. Let $U_{\bar{T}}(x)$ be the largest admissible right endpoint from $x$ ($-\infty$ if none exists), $x_{\max}^{\mathrm{valid}} \triangleq \max\{x \in a\mathbb{N} : U_{\bar{T}}(x) \ge x + s_{\min}\}$ ($-\infty$ if none), and $\mathcal{R}_j \subseteq a\mathbb{N} \cap [0, L]$ be the set of prefix endpoints reachable by exactly $j$ admissible chunks from $0$ ($\mathcal{R}_0 = \{0\}$). Under HGCM (Eqs.~\ref{Eq:Basis_Terms}--\ref{eq:Chunk_Cost}) with $\bm{c}_p^q \ge \bm{0}$, every $\mathcal{R}_j$ ($j \in \{0,\dots,N\}$) is either empty or a contiguous grid interval $\mathcal{R}_j = [\ell_j, u_j] \cap a\mathbb{N}$, updated via
\[
\mathcal{R}_{j+1} =
\begin{cases}
\varnothing, & \mathcal{R}_j = \varnothing \text{ or } \ell_j > x_{\max}^{\mathrm{valid}}, \\
\big[\ell_j + s_{\min},\; U_{\bar{T}}\big(\min(u_j, x_{\max}^{\mathrm{valid}})\big)\big] \cap a\mathbb{N}, & \text{otherwise.}
\end{cases}
\]
Consequently, $\bar{T}$ is feasible for Eq.~\ref{eq:gen_inner} if and only if $L \in \mathcal{R}_N$.
\end{proposition}

\begin{proof}
Because each basis term in Eq.~\ref{Eq:Basis_Terms} sums a non-negative, non-decreasing per-token weight, \ie, $1$, $t+1$, or $\min(K, t+1)$, over $t \in [x, y)$, and $\bm{c}_p^q \ge \bm{0}$, every chunk cost satisfies two monotonicities:
\begin{align*}
&\text{M1}\;\; T_p^q(x, y) \le T_p^q(x', y') \quad \text{whenever } [x, y) \subseteq [x', y'), \\
&\text{M2}\;\; T_p^q(x, x + s) \text{ is non-decreasing in } x \text{ for any fixed length } s > 0.
\end{align*}

\noindent\textbf{Inductive reduction to valid starting points.}
We prove contiguity by induction on $j$. The base case $\mathcal{R}_0 = [0, 0] \cap a\mathbb{N}$ is immediate, and if $\mathcal{R}_j = \varnothing$ then $\mathcal{R}_{j+1} = \varnothing$ trivially. Assume $\mathcal{R}_j = [\ell_j, u_j] \cap a\mathbb{N}$, and for each $x \in a\mathbb{N}$ let $S(x) \triangleq \{y \in a\mathbb{N} : [x, y)\text{ is admissible}\}$ be its one-step reachable set. By~M1, $T_p^q(x, y)$ is non-decreasing in $y$, while by~M2, $T_p^q(x, x + s_{\min})$ is non-decreasing in $x$, so a grid point $x \in a\mathbb{N}$ admits a next admissible chunk ($S(x) \neq \varnothing$) iff $x \le x_{\max}^{\mathrm{valid}}$. Hence the endpoints reachable from $x$ in one chunk form
\[
S(x) =
\begin{cases}
[x + s_{\min},\; U_{\bar{T}}(x)] \cap a\mathbb{N}, & x \le x_{\max}^{\mathrm{valid}}, \\
\varnothing, & \text{otherwise},
\end{cases}
\qquad\text{and}\qquad
\mathcal{R}_{j+1} = \bigcup_{x \in \mathcal{R}_j} S(x).
\]
If $\ell_j > x_{\max}^{\mathrm{valid}}$, every $x \in \mathcal{R}_j$ gives $S(x) = \varnothing$, so $\mathcal{R}_{j+1} = \varnothing$. Otherwise, the non-empty contributors are precisely $x \in [\ell_j, u'_j] \cap a\mathbb{N}$, where $u'_j = \min(u_j, x_{\max}^{\mathrm{valid}})$.

\vspace{2mm}\noindent\textbf{Monotonicity of $U_{\bar{T}}$ and gap-free union.}
To show that $U_{\bar{T}}(x)$ is non-decreasing on $[\ell_j, u'_j] \cap a\mathbb{N}$, take any $x_1 \le x_2$ in this set and let $y = U_{\bar{T}}(x_1)$:
\begin{align*}
y < x_2 + s_{\min} &\implies U_{\bar{T}}(x_2) \ge x_2 + s_{\min} > y = U_{\bar{T}}(x_1) \quad (\text{since } x_2 \le x_{\max}^{\mathrm{valid}}), \\
y \ge x_2 + s_{\min} &\implies s_{\min} \le y - x_2 \le y - x_1 \le s_{\max} \;\text{ and }\; T_p^q(x_2, y) \le T_p^q(x_1, y) \;\text{ by~M1},
\end{align*}
so in the second case $y$ remains admissible from $x_2$ and $U_{\bar{T}}(x_2) \ge U_{\bar{T}}(x_1)$ as well.

Moreover, for consecutive grid points $x$ and $x + a$ in $[\ell_j, u'_j] \cap a\mathbb{N}$, $S(x)$ ends at $U_{\bar{T}}(x) \ge x + s_{\min}$ while $S(x+a)$ starts at $x + s_{\min} + a$, leaving no grid gap between them (as $s_{\min} \in a\mathbb{Z}_{>0}$). Combining this with the monotonicity of $U_{\bar{T}}$ collapses the union to
\[
\mathcal{R}_{j+1}
= \bigcup_{x \in [\ell_j, u'_j] \cap a\mathbb{N}} [x + s_{\min},\; U_{\bar{T}}(x)] \cap a\mathbb{N}
= \big[\ell_j + s_{\min},\; U_{\bar{T}}(u'_j)\big] \cap a\mathbb{N},
\]
which completes the induction.

\vspace{2mm}\noindent\textbf{Bisection and backtracking.}
By definition, $\bar{T}$ is feasible for Eq.~\ref{eq:gen_inner} iff $L \in \mathcal{R}_N$. Since increasing $\bar{T}$ relaxes all pass-budget constraints, feasibility is monotone in $\bar{T}$, so whenever $h_N(\bm{\alpha}, \bm{\beta}) < +\infty$, bisection brackets $h_N(\bm{\alpha}, \bm{\beta})$ to any tolerance $\delta_{\mathrm{in}} > 0$. Whenever $L \in \mathcal{R}_N$, stepping backward from $b_N = L$ and choosing any $b_j \in \mathcal{R}_j$ satisfying $b_{j+1} \in S(b_j)$ recovers a valid partition $\bm{b} \in \mathcal{F}_N$.
\end{proof}

% ==============================================================================

\begin{proposition}[Validity and Finite $\epsilon$-Convergence of Outer Branch-and-Bound]
\label{prop:bnb_correctness}
For any axis-aligned hyper-rectangle $\mathcal{B} = [\bm{l}, \bm{u}] \subseteq [0, 1]^P$, relaxing the pass-budget constraints over $\mathcal{B}$ satisfies $h_N(\bm{u}, \bm{1} - \bm{l}) \le \min_{\bm{r} \in \mathcal{B}} T^{\ast}_N(\bm{r})$. Moreover, when Algorithm~\ref{alg:inner} terminates with a bisection bracket $[\bar{T}_{\mathrm{lo}}, \bar{T}_{\mathrm{hi}}]$ for $(\bm{u}, \bm{1} - \bm{l})$ with $\bar{T}_{\mathrm{lo}} \le h_N(\bm{u}, \bm{1} - \bm{l}) \le \bar{T}_{\mathrm{hi}} \le \bar{T}_{\mathrm{lo}} + \delta_{\mathrm{in}}$, its returned lower endpoint $T_{\mathrm{rel}}(\mathcal{B}) \triangleq \bar{T}_{\mathrm{lo}}$ is a certified lower bound satisfying
\[
h_N(\bm{u}, \bm{1} - \bm{l}) - \delta_{\mathrm{in}} \le T_{\mathrm{rel}}(\mathcal{B}) \le h_N(\bm{u}, \bm{1} - \bm{l}) \le \min_{\bm{r} \in \mathcal{B}} T^{\ast}_N(\bm{r}).
\]
Fix $\epsilon > 0$ and choose an inner bisection tolerance $\delta_{\mathrm{in}}$ satisfying $0 < \delta_{\mathrm{in}} < \epsilon / 2$. If every stage has strictly positive minimum forward and backward chunk costs over $\mathcal{F}_N$, then Algorithm~\ref{alg:outer} (passing $\delta_{\mathrm{in}}$ to every call of Algorithm~\ref{alg:inner}) terminates in finite steps and returns a partition $\bm{b}^{\mathrm{best}} \in \mathcal{F}_N$ satisfying $T_{\mathrm{slot}}(\bm{b}^{\mathrm{best}}) \le \min_{\bm{b} \in \mathcal{F}_N} T_{\mathrm{slot}}(\bm{b}) + \epsilon$.
\end{proposition}

\begin{proof}
\noindent\textbf{Box relaxation and $\epsilon$-optimality.}
By Eq.~\ref{eq:gen_inner}, $h_N(\bm{\alpha}, \bm{\beta})$ is coordinate-wise non-increasing in $(\bm{\alpha}, \bm{\beta})$ because larger budget fractions relax all constraints. For any $\bm{r} \in \mathcal{B} = [\bm{l}, \bm{u}]$, we have $\bm{r} \le \bm{u}$ and $\bm{1} - \bm{r} \le \bm{1} - \bm{l}$ component-wise, so
\[
T_{\mathrm{rel}}(\mathcal{B}) \le h_N(\bm{u}, \bm{1} - \bm{l}) \le h_N(\bm{r}, \bm{1} - \bm{r}) = T^{\ast}_N(\bm{r}),
\]
where the first inequality and $h_N(\bm{u}, \bm{1} - \bm{l}) - \delta_{\mathrm{in}} \le T_{\mathrm{rel}}(\mathcal{B})$ follow directly from the bisection bracket $[\bar{T}_{\mathrm{lo}}, \bar{T}_{\mathrm{hi}}]$ of width at most $\delta_{\mathrm{in}}$ maintained by Algorithm~\ref{alg:inner}. With each reduced vector in $[0, 1]^{P_{\mathrm{eff}}}$ expanded back to $[0, 1]^P$ by stage cost profile, every positive-width search box $[\bm{l}', \bm{u}'] \subseteq [0, 1]^{P_{\mathrm{eff}}}$ satisfies $\bm{u}' > \bm{0}$, $\bm{1} - \bm{l}' > \bm{0}$, and $\bm{m}' \in (0, 1)^{P_{\mathrm{eff}}}$, so every call to Algorithm~\ref{alg:inner} from Algorithm~\ref{alg:outer} has strictly positive budget fractions and finite $h_N$, and terminates in finitely many bisection steps since $\delta_{\mathrm{in}} > 0$.

At the start of every iteration of Algorithm~\ref{alg:outer}, each point in the reduced search space $[0, 1]^{P_{\mathrm{eff}}}$ lies either in an active box $\mathcal{B} \in \mathcal{Q}$ or in a sub-box $\mathcal{B}'$ previously pruned under $T_{\mathrm{rel}}(\mathcal{B}') \ge T_{\mathrm{best}} - \epsilon$, because the reduced unit box is initially in $\mathcal{Q}$ and every popped box is exactly split into two sub-boxes that are either pushed back into $\mathcal{Q}$ or pruned. Since $T_{\mathrm{best}}$ only decreases, every pruned sub-box permanently satisfies $T^{\ast}_N(\bm{r}) \ge T_{\mathrm{rel}}(\mathcal{B}') \ge T_{\mathrm{best}} - \epsilon$. Algorithm~\ref{alg:outer} terminates in one of two ways: either the \texttt{while} check at line~4 fails with $\mathcal{Q} = \varnothing$ at the start of an iteration, so every point in the reduced search space lies in a pruned sub-box, or it exits via the \texttt{break} at line~7 after popping a minimum-key box $\mathcal{B}_{\min}$ with $T_{\mathrm{rel}}(\mathcal{B}_{\min}) \ge T_{\mathrm{best}} - \epsilon$, in which case both $\mathcal{B}_{\min}$ and every box remaining in $\mathcal{Q}$ satisfy $T_{\mathrm{rel}}(\mathcal{B}) \ge T_{\mathrm{best}} - \epsilon$ while all other points in the reduced search space lie in pruned sub-boxes. Because merging identical stages preserves the global minimum (as shown in the effective dimension reduction argument below), both cases together with Proposition~\ref{thm:bi_level_equiv} guarantee
\[
T_{\mathrm{slot}}(\bm{b}^{\mathrm{best}}) = T_{\mathrm{best}} \le \min_{\bm{r} \in [0, 1]^P} T^{\ast}_N(\bm{r}) + \epsilon = \min_{\bm{b} \in \mathcal{F}_N} T_{\mathrm{slot}}(\bm{b}) + \epsilon.
\]

\vspace{1mm}\noindent\textbf{Finite termination.}
To keep the pass-ratio denominators bounded away from zero, let $T_{\mathrm{best}}^0$ be the initial best slot duration and $\underline{T}_p^q > 0$ be the minimum peak cost of pass $q \in \{\mathrm{fw}, \mathrm{bw}\}$ on stage $p$ over $\mathcal{F}_N$. Since $\underline{T}_p^{\mathrm{fw}} + \underline{T}_p^{\mathrm{bw}} \le T_{\mathrm{best}}^0$ for all $p$, the boundary margin
\[
\gamma \triangleq \frac{\min_p \min(\underline{T}_p^{\mathrm{fw}},\, \underline{T}_p^{\mathrm{bw}})}{T_{\mathrm{best}}^0}
\]
lies in $(0, 1/2]$. Suppose a sub-box $\mathcal{B}' = [\bm{l}', \bm{u}']$ encroaches on the boundary with $u'_p < \gamma$ for some $p$. Because every feasible partition incurs at least $\underline{T}_p^{\mathrm{fw}}$ on stage $p$ and $\gamma \le \underline{T}_p^{\mathrm{fw}} / T_{\mathrm{best}}^0$, Eq.~\ref{eq:gen_inner} gives
\[
h_N(\bm{u}', \bm{1} - \bm{l}') \ge \frac{\underline{T}_p^{\mathrm{fw}}}{u'_p} > \frac{\underline{T}_p^{\mathrm{fw}}}{\gamma} \ge T_{\mathrm{best}}^0 \ge T_{\mathrm{best}},
\]
and the same chain holds symmetrically with $\underline{T}_p^{\mathrm{bw}} / (1 - l'_p)$ when $1 - l'_p < \gamma$. Since $T_{\mathrm{rel}}(\mathcal{B}') \ge h_N(\bm{u}', \bm{1} - \bm{l}') - \delta_{\mathrm{in}}$ and $0 < 2\delta_{\mathrm{in}} < \epsilon$, we obtain
\[
T_{\mathrm{rel}}(\mathcal{B}') > T_{\mathrm{best}} - \delta_{\mathrm{in}} > T_{\mathrm{best}} - \epsilon,
\]
so any such sub-box is pruned without entering $\mathcal{Q}$.

To cover sub-boxes that straddle $\gamma$, we halve this margin and define the compact cube $\mathcal{D} \triangleq [\gamma/2, 1]^{2P}$. On $\mathcal{D}$, every denominator is at least $\gamma/2 > 0$, so Eq.~\ref{eq:gen_inner} reduces to
\[
h_N(\bm{\alpha}, \bm{\beta}) = \min_{\bm{b} \in \mathcal{F}_N} \max_{p, i} \max\!\left(\frac{T_{p,i}^{\mathrm{fw}}(\bm{b})}{\alpha_p},\, \frac{T_{p,i}^{\mathrm{bw}}(\bm{b})}{\beta_p}\right).
\]
For each fixed $\bm{b} \in \mathcal{F}_N$, every ratio inside the maximum is continuous on $\mathcal{D}$ (since $\alpha_p, \beta_p \ge \gamma/2 > 0$), so taking the maximum over the $2PN$ stage-chunk pass terms yields a continuous function of $(\bm{\alpha}, \bm{\beta})$. Because $\mathcal{F}_N$ is also finite over grid boundaries in $[0, L]$, taking the minimum over $\bm{b} \in \mathcal{F}_N$ preserves continuity; hence $h_N$ is continuous on the compact cube $\mathcal{D}$ and therefore uniformly continuous. Since $\epsilon - 2\delta_{\mathrm{in}} > 0$, there exists $\delta_1 > 0$ such that $|h_N(\bm{\alpha}, \bm{\beta}) - h_N(\bm{\alpha}', \bm{\beta}')| \le \epsilon - 2\delta_{\mathrm{in}}$ whenever $\|(\bm{\alpha}, \bm{\beta}) - (\bm{\alpha}', \bm{\beta}')\|_\infty < \delta_1$ on $\mathcal{D}$. Setting $\delta \triangleq \min(\delta_1, \gamma/2) \in (0, \gamma/2]$ preserves this guarantee while ensuring $\delta \le \gamma/2$.

Now consider any sub-box $\mathcal{B}' = [\bm{l}', \bm{u}']$ with $\|\bm{u}' - \bm{l}'\|_\infty < \delta$ that enters $\mathcal{Q}$. By the boundary check above, it must satisfy $u'_p \ge \gamma$ and $1 - l'_p \ge \gamma$ for all $p$, otherwise it would have been pruned without entering $\mathcal{Q}$. Combining these bounds with $u'_p - l'_p < \delta \le \gamma/2$ yields $l'_p > \gamma/2$ and $1 - u'_p > \gamma/2$, so for the midpoint $\bm{m}' = (\bm{l}' + \bm{u}')/2$, every coordinate satisfies
\[
\frac{\gamma}{2} < l'_p \le m'_p \le u'_p \le 1 \qquad \text{and} \qquad \frac{\gamma}{2} < 1 - u'_p \le 1 - m'_p \le 1 - l'_p \le 1.
\]
Hence both $(\bm{u}', \bm{1} - \bm{l}')$ and $(\bm{m}', \bm{1} - \bm{m}')$ lie in $\mathcal{D}$, with $\ell_\infty$-distance $\frac{1}{2}\|\bm{u}' - \bm{l}'\|_\infty < \delta/2 < \delta$, which gives $T^{\ast}_N(\bm{m}') - h_N(\bm{u}', \bm{1} - \bm{l}') \le \epsilon - 2\delta_{\mathrm{in}}$. Moreover, since $\mathcal{B}'$ passed into $\mathcal{Q}$, Algorithm~\ref{alg:outer} solved at $\bm{m}'$ to obtain a partition $\bm{b}_m \in \mathcal{F}_N$ feasible under the upper bisection endpoint $\bar{T}_{\mathrm{hi}}(\bm{m}') \le T^{\ast}_N(\bm{m}') + \delta_{\mathrm{in}}$. Because $T_{p,i}^{\mathrm{fw}}(\bm{b}_m) \le m'_p \bar{T}_{\mathrm{hi}}(\bm{m}')$ and $T_{p,i}^{\mathrm{bw}}(\bm{b}_m) \le (1 - m'_p) \bar{T}_{\mathrm{hi}}(\bm{m}')$ for all $p, i$, taking stage-wise maxima and summing gives $T_{\mathrm{best}} \le T_{\mathrm{slot}}(\bm{b}_m) \le \bar{T}_{\mathrm{hi}}(\bm{m}') \le T^{\ast}_N(\bm{m}') + \delta_{\mathrm{in}}$. Meanwhile, $T_{\mathrm{rel}}(\mathcal{B}') \ge h_N(\bm{u}', \bm{1} - \bm{l}') - \delta_{\mathrm{in}}$. Combining these bounds yields
\[
T_{\mathrm{best}} - T_{\mathrm{rel}}(\mathcal{B}') \le \big(T^{\ast}_N(\bm{m}') + \delta_{\mathrm{in}}\big) - \big(h_N(\bm{u}', \bm{1} - \bm{l}') - \delta_{\mathrm{in}}\big) \le (\epsilon - 2\delta_{\mathrm{in}}) + 2\delta_{\mathrm{in}} = \epsilon,
\]
so popping $\mathcal{B}'$ triggers termination without further bisection. Since longest-edge bisection halves the diameter every $P_{\mathrm{eff}} \le P$ levels, Algorithm~\ref{alg:outer} terminates in finite steps.
\end{proof}

\noindent\textbf{Effective dimension reduction.}
Stages sharing identical cost parameters $(\omega_p^q, \bm{c}_p^q)$ attain the same optimal pass ratio $r_p^{\ast}(\bm{b})$ in Proposition~\ref{thm:bi_level_equiv} and can therefore share a single ratio variable without altering the global minimum. This reduces the outer search dimension in Algorithm~\ref{alg:outer} from $P$ to the number of distinct stage profiles $P_{\mathrm{eff}} \le P$ (e.g., $P_{\mathrm{eff}} = 1$ for homogeneous stages).

\vspace{2mm}\noindent\textbf{Closed-form special case.}
In the proportional special case where $\bm{c}_p^q \propto (c_1, c_2, 0)$, $\omega_p^q = 0$, $s_{\min} = 0$, $s_{\max} = L$, and boundaries are continuous, all pass and stage peaks coincide on the same chunk, reducing $T_{\mathrm{slot}}$ minimization to equalizing the linear-quadratic potential $\Phi(x) = (c_1 + \frac{c_2}{2})x + \frac{c_2}{2}x^2$. When $c_2 = 0$ and $c_1 > 0$, $\Phi(x) = c_1 x$ directly yields uniform partitioning $b_i = \frac{i}{N}L$. When $c_2 > 0$, equalizing $\Phi$ yields the closed-form partition
\[
b_i = \sqrt{L_{\ast}^2 + \frac{i}{N} L(L + 2L_{\ast})} - L_{\ast},
\qquad
L_{\ast} \triangleq \frac{c_1 + c_2/2}{c_2},
\]
which smoothly recovers uniform partitioning as $L_{\ast}/L \to \infty$ (linear-dominated regime) and the continuous square-root scaling $b_i = L\sqrt{i/N}$ as $L_{\ast}/L \to 0$ (quadratic-dominated regime). Rather than reproducing a formula from prior work, this continuous square-root limit characterizes the pure-quadratic attention regime that TeraPipe~\cite{TeraPipe} and Seq1F1B~\cite{Seq1F1B} address through dynamic programming over profiled latency and discrete FLOPs balancing, respectively.

% ==============================================================================

\subsection{Algorithms of the Slot-Duration-Oriented Partition Solver}
Algorithms~\ref{alg:outer} and~\ref{alg:inner} detail the outer branch-and-bound and inner bisection procedures of SDPS in Section~\ref{sec:solver}, referred to as \textsc{SolveOuter} and \textsc{SolveInner}, respectively. In \textsc{SolveOuter}, $T_{\mathrm{best}}$ tracks the best-known slot duration $T_{\mathrm{slot}}(\bm{b}^{\mathrm{best}})$, while $T_{\mathrm{rel}}$ and $T_{\mathrm{rel}}'$ denote the certified lower bounds (the lower bisection endpoints $\bar{T}_{\mathrm{lo}}$) returned by \textsc{SolveInner} on the box-relaxed subproblems. All calls to \textsc{SolveInner} from \textsc{SolveOuter} share $\{(\omega^q_p, \bm{c}^q_p)\}$, $\mathcal{F}_N$, and the same inner tolerance $\delta_{\mathrm{in}} \in (0, \epsilon/2)$. When \textsc{SolveOuter} passes reduced vectors in $[0, 1]^{P_{\mathrm{eff}}}$ to \textsc{SolveInner}, each stage uses the entry corresponding to its cost profile (equivalently replicating entries back to $[0, 1]^P$ by profile group); we follow the same convention when evaluating $h_N$ on reduced boxes in the proof of Proposition~\ref{prop:bnb_correctness}. In \textsc{SolveInner}, $h_N(\bm{\alpha}, \bm{\beta})$ denotes the minimal feasible budget under pass fractions $(\bm{\alpha}, \bm{\beta})$, $U_{\bar{T}}(x)$ returns the furthest valid chunk endpoint reachable from $x$ under budget $\bar{T}$, and the procedure returns $(\bm{b}, \bar{T}_{\mathrm{lo}})$ with $\bm{b}$ recovered at the final feasible upper endpoint $\bar{T}_{\mathrm{hi}}$. The exactness of reachable-interval propagation in \textsc{SolveInner} follows from Proposition~\ref{prop:interval_prop}, and under the assumptions of Proposition~\ref{prop:bnb_correctness}, \textsc{SolveOuter} achieves finite $\epsilon$-convergence.

\renewcommand{\algorithmiccomment}[1]{\hfill$\triangleright$ #1}
\begin{algorithm}[htbp]
\caption{Outer Best-First Branch-and-Bound (\textsc{SolveOuter})}
\label{alg:outer}
\begin{algorithmic}[1]
\REQUIRE HGCM cost parameters $\{(\omega^{q}_{p}, \bm{c}^{q}_{p})\}$, feasible partition set $\mathcal{F}_{N}$, outer tolerance $\epsilon > 0$, and inner tolerance $0 < \delta_{\mathrm{in}} < \epsilon / 2$
\ENSURE $\epsilon$-optimal partition $\bm{b}^{\ast}_{N}$
\STATE Merge ratio variables across stages with identical $(\omega^{q}_{p}, \bm{c}^{q}_{p})$ to form $[\bm{0}, \bm{1}] = [0, 1]^{P_{\mathrm{eff}}}$;
\STATE $(\bm{b}^{\mathrm{best}}, \_) \gets \textsc{SolveInner}(\bm{1}/2, \bm{1}/2)$; \quad $T_{\mathrm{best}} \gets T_{\mathrm{slot}}(\bm{b}^{\mathrm{best}})$; \COMMENT{Initialize the best solution}
\STATE $(\_, T_{\mathrm{rel}}) \gets \textsc{SolveInner}(\bm{1}, \bm{1})$; \quad $\mathcal{Q} \gets \{([\bm{0}, \bm{1}], T_{\mathrm{rel}})\}$; \COMMENT{Initialize the priority queue}
\WHILE{$\mathcal{Q} \neq \varnothing$}
    \STATE Pop $([\bm{l}, \bm{u}], T_{\mathrm{rel}})$ with minimum $T_{\mathrm{rel}}$ from $\mathcal{Q}$; \COMMENT{Best-first selection}
    \IF{$T_{\mathrm{best}} - T_{\mathrm{rel}} \le \epsilon$}
        \STATE \textbf{break}; \COMMENT{Global $\epsilon$-optimality reached}
    \ENDIF
    \STATE Bisect $[\bm{l}, \bm{u}]$ along its longest edge into two sub-boxes;
    \FOR{each sub-box $[\bm{l}', \bm{u}']$}
        \STATE $(\_, T_{\mathrm{rel}}') \gets \textsc{SolveInner}(\bm{u}', \bm{1}-\bm{l}')$; \COMMENT{Lower bound for sub-box pruning}
        \IF{$T_{\mathrm{rel}}' < T_{\mathrm{best}} - \epsilon$}
            \STATE $\bm{m}' \gets (\bm{l}' + \bm{u}')/2$; \,\, $(\bm{b}_{m}, \_) \gets \textsc{SolveInner}(\bm{m}', \bm{1}-\bm{m}')$; \COMMENT{Evaluate sub-box midpoint}
            \IF{$T_{\mathrm{slot}}(\bm{b}_{m}) < T_{\mathrm{best}}$}
                \STATE $\bm{b}^{\mathrm{best}} \gets \bm{b}_{m}$; \quad $T_{\mathrm{best}} \gets T_{\mathrm{slot}}(\bm{b}_{m})$; \COMMENT{Update the best solution}
            \ENDIF
            \STATE Push $([\bm{l}', \bm{u}'], T_{\mathrm{rel}}')$ into $\mathcal{Q}$; \COMMENT{Update the priority queue}
        \ENDIF
    \ENDFOR
\ENDWHILE
\RETURN $\bm{b}^{\ast}_{N} \gets \bm{b}^{\mathrm{best}}$;
\end{algorithmic}
\end{algorithm}

\begin{algorithm}[H]
\caption{Inner Bisection and Reachable-Interval Propagation (\textsc{SolveInner})}
\label{alg:inner}
\begin{algorithmic}[1]
\REQUIRE Budget fractions $\bm{\alpha}, \bm{\beta} \in [0, 1]^P$ with $h_N(\bm{\alpha}, \bm{\beta}) < +\infty$, HGCM cost parameters $\{(\omega^{q}_{p}, \bm{c}^{q}_{p})\}$, feasible set $\mathcal{F}_{N}$, and inner tolerance $\delta_{\mathrm{in}} > 0$
\ENSURE Feasible partition $\bm{b} \in \mathcal{F}_{N}$ (valid under $\bar{T}_{\mathrm{hi}}$) and lower bound $\bar{T}_{\mathrm{lo}}$ from a final bracket $[\bar{T}_{\mathrm{lo}}, \bar{T}_{\mathrm{hi}}]$ satisfying $\bar{T}_{\mathrm{lo}} \le h_N(\bm{\alpha}, \bm{\beta}) \le \bar{T}_{\mathrm{hi}} \le \bar{T}_{\mathrm{lo}} + \delta_{\mathrm{in}}$
\STATE Initialize $[\bar{T}_{\mathrm{lo}}, \bar{T}_{\mathrm{hi}}]$ with $\bar{T}_{\mathrm{lo}} \le h_N(\bm{\alpha}, \bm{\beta}) \le \bar{T}_{\mathrm{hi}}$ and $\bar{T}_{\mathrm{hi}}$ finite and feasible;
\WHILE{$\bar{T}_{\mathrm{hi}} - \bar{T}_{\mathrm{lo}} > \delta_{\mathrm{in}}$}
    \STATE $\bar{T} \gets (\bar{T}_{\mathrm{lo}} + \bar{T}_{\mathrm{hi}}) / 2$; \COMMENT{Bisection trial budget}
    \STATE Binary search for $x^{\mathrm{valid}}_{\max}$, the rightmost starting point of a valid chunk under $\bar{T}$, or $-\infty$ if none;
    \STATE $\ell_0 \gets 0, \; u_0 \gets 0$; \,\, $\texttt{feasible} \gets \textsc{True}$; \COMMENT{Reachable interval $[\ell_j, u_j]$ after $j$ chunks}
    \FOR{$j = 0$ \textbf{to} $N - 1$}
        \IF{$\ell_j > x^{\mathrm{valid}}_{\max}$}
            \STATE $\texttt{feasible} \gets \textsc{False}$; \,\, \textbf{break}; \COMMENT{Leftmost $\ell_j$ cannot fit $s_{\min}$}
        \ENDIF
        \STATE $\ell_{j+1} \gets \ell_j + s_{\min}$; \,\, $u_{j+1} \gets U_{\bar{T}}(\min(u_j, x^{\mathrm{valid}}_{\max}))$; \COMMENT{Furthest valid endpoint via binary search}
    \ENDFOR
    \IF{$\texttt{feasible}$ \textbf{and} $\ell_N \le L \le u_N$}
        \STATE $\bar{T}_{\mathrm{hi}} \gets \bar{T}$; \COMMENT{Feasible; tighten bracket}
    \ELSE
        \STATE $\bar{T}_{\mathrm{lo}} \gets \bar{T}$; \COMMENT{Infeasible; raise bracket}
    \ENDIF
\ENDWHILE
\STATE Re-propagate $\{[\ell_j, u_j]\}_{j=0}^{N}$ at $\bar{T} = \bar{T}_{\mathrm{hi}}$ (lines~4--11) and backtrack from $b_N = L$ through $\{[\ell_j, u_j] \cap a\mathbb{N}\}_{j=0}^{N}$ to recover $\bm{b} \in \mathcal{F}_{N}$;
\RETURN $(\bm{b}, \bar{T}_{\mathrm{lo}})$;
\end{algorithmic}
\end{algorithm}

\end{document}